\documentclass[11pt]{amsart}
\usepackage[T1]{fontenc}
\usepackage[utf8]{inputenc}
\usepackage{mathptmx}
\usepackage[margin=2.6cm]{geometry}
\usepackage{amsmath,amssymb,amsthm}
\usepackage{booktabs,array}
\usepackage{enumitem}
\usepackage{needspace}
\usepackage{microtype}
\usepackage[colorlinks=true,linkcolor=blue,citecolor=blue]{hyperref}

\newtheorem{theorem}{Theorem}[section]
\newtheorem{lemma}[theorem]{Lemma}
\newtheorem{proposition}[theorem]{Proposition}
\newtheorem{corollary}[theorem]{Corollary}
\theoremstyle{remark}
\newtheorem{remark}[theorem]{Remark}
\numberwithin{equation}{section}

\newcommand{\F}{\mathbb{F}}
\newcommand{\Z}{\mathbb{Z}}
\newcommand{\T}{\mathrm{T}}
\newcommand{\Nm}{\mathrm{Nm}}
\newcommand{\Tr}{\mathrm{Tr}}
\newcommand{\PF}{\mathbb{P}(F)}
\newcommand{\PT}{\mathbb{P}(T_0)}
\newcommand{\Rad}{\mathrm{Rad}}
\newcommand{\Gal}{\mathrm{Gal}}
\newcommand{\cV}{\mathcal{V}}

\hypersetup{
  pdftitle={A cubic analogue of Niho exponents: decimations of m-sequences
    with four-valued cross-correlation for every prime},
  pdfauthor={Eda Tekin}
}

\makeatletter
\renewcommand{\@setauthors}{%
  \begingroup
  \centering
  \vspace{5pt}%
  {\normalfont\normalsize\bfseries \authors\par}%
  \vspace{4pt}%
  \normalfont\small
  \authoraffiliation\par
  \vspace{2pt}%
  \hypersetup{hidelinks}%
  \authorcontacts\par
  \endgroup
}
\makeatother

\begin{document}

\title[A cubic analogue of Niho exponents]{A cubic analogue of Niho
exponents: decimations of $m$-sequences with four-valued
cross-correlation for every prime}
\author[E. Tekin]{Eda Tekin}
\newcommand{\authoraffiliation}{%
  Division of Quantitative Methods, Faculty of Business\\
  Karabuk University, Karabuk, Türkiye}
\newcommand{\authorcontacts}{%
  \href{mailto:edavatansever@karabuk.edu.tr}{edavatansever@karabuk.edu.tr};%
  \;
  \href{mailto:tedatekin@gmail.com}{tedatekin@gmail.com}}

\begin{abstract}
Let $q=p^e$ with $p$ prime and $e\ge1$, and let $r\ge 3$ be odd. Set $Q=q^r$ and
$N=Q^3-1$. For $1\le i<3r$ with $\gcd(i,3r)=1$ and $j\in\{1,2\}$,
let $d$ be the unique residue modulo $N$ satisfying
$d(q^i+1)\equiv q^iQ^j+1\pmod N$ and $d\equiv1\pmod{q-1}$.
We determine the cross-correlation distribution of a $p$-ary
$m$-sequence of period $N$ and its $d$-decimation.
The cross-correlation takes exactly four values if
$rj\not\equiv i\pmod 3$ and $q\not\equiv2\pmod 3$, and five otherwise.
For fixed $(q,r)$ with $q\not\equiv2\pmod 3$, the four-valued
decimations in this construction form $\varphi(3r)/2$ equivalence
classes. None of these classes contains a decimation from the infinite
four-valued families listed by Helleseth and Li. For every prime $p$
and every odd $m\ge3$, we obtain at least $m-1$ such classes over
$\F_{p^{6m}}$. This gives new infinite families in every prime
characteristic and answers Open Problem~5 in their survey.
For $r=3$ the decimations are of Kasami type. For $q=3$ the
four-valued distribution coincides with that of a known ternary family.
Our cubic analogue of Niho's reduction expresses the Weil sum in
terms of the number of absolute points of a sesquilinear form on
$\F_Q^3$. For non-degenerate forms, we give a short proof of
Kestenband's theorem on the sizes of $\sigma$-conics.
\end{abstract}


\maketitle

\section{Introduction}\label{sec:intro}

\subsection{The problem}
Let $p$ be a prime, $F$ a finite field with $p^n$ elements, $N=p^n-1$,
$\Tr\colon F\to\F_p$ the absolute trace, $\omega=\exp(2\pi\sqrt{-1}/p)$ and
$\xi$ a primitive element of $F$. For an integer $d$ with $\gcd(d,N)=1$, the
cross-correlation between the $m$-sequence $(\Tr(\xi^t))_t$ and its
$d$-decimation $(\Tr(\xi^{dt}))_t$ at the shift $h$ is
\[
C_d(h)=\sum_{x\in F^*}\omega^{\Tr(\xi^hx)-\Tr(x^d)},\qquad 0\le h<N .
\]
With the Weil sums
\[
W_d(a)=\sum_{x\in F}\omega^{\Tr(x^d-ax)}\qquad(a\in F)
\]
we have $C_d(h)=\overline{W_d(\xi^h)}-1$. Two decimations $d$, $d'$ are
\emph{equivalent} if $d'\equiv p^sd$ or $d'd\equiv p^s\pmod N$ for some $s$;
equivalent decimations have the same correlation distribution
\cite[Theorem~3.1]{Hel76}, \cite[Lemma~2]{HL}. We say that $d$ is \emph{$v$-valued} if
$C_d$ takes exactly $v$ values.

Helleseth and Li \cite{HL} survey decimations for which $C_d$ takes
at most three values. We compare our construction with the following
infinite families of four-valued decimations from
\cite[Theorems~4 and~5]{HL} (see also \cite[Section~1]{KW}).
\begin{itemize}[leftmargin=2.2em]
\item[(N)] $p=2$, $n\equiv 0\pmod 4$: the five families of \cite[Theorem~4]{HL}, due
to Niho \cite{Niho}, Dobbertin \cite{Dob98}, Helleseth and Rosendahl
\cite{HR05}, and Dobbertin, Felke, Helleseth and Rosendahl \cite{DFHR}; the
last one, of Niho type, covers the others, and all are four-valued with
$W_d(a)\ge -2^{n/2}$ \cite[Theorem~4]{HL};
\item[(H)] $p$ odd, $n$ even, $p^{n/2}\not\equiv 2\pmod 3$:
$d=2p^{n/2}-1$, due to Helleseth \cite[Theorem~4.13]{Hel76};
\item[(Z)] $p=3$, $n=3k$, $k\ge 3$ odd (for $k=1$ two of the four values
coincide):
$d=3^k+2$ and $d=3^{2k}+2$, due to
Zhang, Li, Feng and Ge \cite{ZLFG} and Xia, Helleseth and Wu \cite{XHW}; see
also \cite{XQ}.
\end{itemize}
Helleseth and Li also report numerical examples outside these
families. In \cite[Open Problem~5]{HL}, they ask for new infinite
classes of four-valued decimations for every prime $p$.
For every prime $p$ and odd $m\ge 3$, we construct at least
$m-1$ inequivalent four-valued decimations over $\F_{p^{6m}}$ outside
\textup{(N)}, \textup{(H)} and \textup{(Z)} (Corollary~\ref{cor:count}).

\subsection{The decimations}
Throughout the paper $q=p^e$, $r\ge 3$ is an \emph{odd} integer, and
\[
Q=q^r,\qquad F=\F_{Q^3},\qquad K=\F_Q,\qquad n=3re,\qquad
N=Q^3-1,\qquad \theta=Q^2+Q+1 .
\]
Let $i$ be an integer with $1\le i<3r$ and $\gcd(i,3r)=1$, and
$j\in\{1,2\}$. By
Lemma~\ref{lem:arith} the congruence
\begin{equation}\label{eq:defd}
d\,(q^i+1)\equiv q^iQ^j+1 \pmod N
\end{equation}
has exactly $\gcd(2,q-1)$ solutions modulo $N$. Exactly one satisfies
\begin{equation}\label{eq:normd}
d\equiv 1\pmod{q-1}.
\end{equation}
We denote this \emph{normalised} solution by $d=d_{i,j}$.
It is coprime to $N$. For fixed $j$, it depends on $i$ only through
its residue modulo $3r$. If $p=2$, then
$d\equiv(q^iQ^j+1)(q^i+1)^{-1}\pmod N$.

Niho exponents are the exponents $d\equiv 1\pmod{p^{n/2}-1}$; for them $W_d$
is governed by an equation over the quadratic extension
$\F_{p^n}/\F_{p^{n/2}}$ \cite{Niho,Ros,HL}. Our $d$ satisfies
$d\equiv 1\pmod{Q-1}$, and $W_d$ is governed by a form on the cubic
extension $F/K$. With $\sigma(x)=x^{q^i}$ and $\tau(x)=x^{Q^j}$, a generator
of $\Gal(F/K)$, the congruence \eqref{eq:defd} says that
$(y\sigma(y))^d=y\,\sigma(\tau(y))$ for $y\in F$. Thus \eqref{eq:defd}
relates the two Gold exponents $q^{i+rj}+1=q^iQ^j+1$ and $q^i+1$; for $p$
odd it determines $d$ only together with the normalisation
\eqref{eq:normd}. The first step of the reduction in
Proposition~\ref{prop:niho} applies to every $d\equiv 1\pmod{Q-1}$,
including the exponents of the family (Z) after multiplication by a
suitable power of $3$ (Section~\ref{sec:known}). For our $d$, the
substitution $u=y\sigma(y)$ leads to the sesquilinear form $H_a$ of
\eqref{eq:Ha}, and for $a\ne 0$ Lemma~\ref{lem:WS} expresses $W_d(a)$
through the Weil sums of the quadratic forms
$\Tr\bigl(\lambda(y^{q^iQ^j+1}-a\,y^{q^i+1})\bigr)$, $\lambda\in K^*$.

\subsection{Results}
Put
\begin{equation}\label{eq:nu}
\nu=\nu(q,r,i,j)=
\begin{cases}
q+1 & \text{if } rj\equiv i \pmod 3,\\
2 & \text{if } rj\not\equiv i \pmod 3 \text{ and } q\equiv 1\pmod 3,\\
1 & \text{if } rj\not\equiv i \pmod 3 \text{ and } q\equiv 0\pmod 3,\\
0 & \text{if } rj\not\equiv i \pmod 3 \text{ and } q\equiv 2\pmod 3,
\end{cases}
\end{equation}
and let $\Nm\colon F^*\to K^*$ be the norm of $F/K$. We call the pair $(i,j)$
\emph{exceptional} if $rj\equiv i\pmod 3$. If $3\mid r$ no pair is
exceptional; if $3\nmid r$, for each $i$ exactly one $j$ is exceptional.

\begin{theorem}\label{thm:main}
Let $d=d_{i,j}$ and $\nu=\nu(q,r,i,j)$. Then $\gcd(d,N)=1$,
$d\equiv 1\pmod{Q-1}$, all $W_d(a)$ are integers, and for $a\in F^*$:
\begin{enumerate}[label=\textup{(\roman*)}]
\item $W_d(1)=q^{2r}(\nu-1)$.
\item Exactly $q^r+1-\nu$ elements $a\ne 1$ satisfy $W_d(a)=q^{2r}$.
All such $a$ satisfy $\Nm(a)=1$.
\item For each $\varepsilon\in\{-1,1\}$, exactly
$\frac12\,q^{r-1}\bigl(q^{2r}-q^r-(\nu-1)(\nu-2)\bigr)$
elements $a\in F^*$ satisfy $W_d(a)=\varepsilon q^{(3r+1)/2}$.
All such $a$ satisfy $\Nm(a)\ne 1$.
\item $W_d(a)=0$ for all other $a\in F^*$.
\end{enumerate}
Moreover $W_d(a)\in\{0,\pm q^{(3r+1)/2}\}$ if $\Nm(a)\neq 1$, and
$W_d(a)\in\{0,q^{2r}\}$ if $\Nm(a)=1$ and $a\ne 1$.
\end{theorem}

Since $r\ge 3$, the numbers $0$, $\pm q^{(3r+1)/2}$, $\pm q^{2r}$,
$q^{2r+1}$ are distinct and all multiplicities in (ii)--(iv) are positive
(Section~\ref{sec:proofmain}). Since the $W_d(a)$ are integers,
$C_d(h)=W_d(\xi^h)-1$.

\Needspace{14\baselineskip}
\begin{corollary}[four values]\label{cor:four}
Let $rj\not\equiv i\pmod 3$ and $q\not\equiv 2\pmod 3$. Then $C_d$,
$d=d_{i,j}$, takes exactly four values:
\begin{center}
\begin{tabular}{ll}
\toprule
value of $C_d(h)$ & number of shifts $h$\\
\midrule
$-1-q^{(3r+1)/2}$ & $\frac12(q^{3r-1}-q^{2r-1})$\\[2pt]
$-1$ & $q^{3r}-q^{3r-1}+q^{2r-1}-q^r-1$\\[2pt]
$-1+q^{(3r+1)/2}$ & $\frac12(q^{3r-1}-q^{2r-1})$\\[2pt]
$-1+q^{2r}$ & $q^r$\\
\bottomrule
\end{tabular}
\end{center}
Here $C_d(0)=-1+q^{2r}$ if $q\equiv 1\pmod 3$ and $C_d(0)=-1$ if $p=3$.
\end{corollary}

\Needspace{14\baselineskip}
\begin{corollary}[five values]\label{cor:five}
Let $d=d_{i,j}$ and $R=q^{(3r+1)/2}$. In each of the following
cases, $C_d$ takes exactly five values.
\begin{enumerate}[label=\textup{(\alph*)}]
\item $rj\not\equiv i\pmod 3$ and $q\equiv2\pmod 3$ ($\nu=0$).
\item $rj\equiv i\pmod 3$ ($\nu=q+1$).
\end{enumerate}
Put $B_\nu=\frac12 q^{r-1}\bigl(Q^2-Q-(\nu-1)(\nu-2)\bigr)$.
The first row corresponds to $h=0$.
\begin{center}
\begin{tabular}{ll}
\toprule
value of $C_d(h)$ & number of shifts $h$\\
\midrule
$-1+Q^2(\nu-1)$ & $1$\\
$-1+Q^2$ & $Q+1-\nu$\\
$-1\pm R$ & $B_\nu$ for each sign\\
$-1$ & $Q^3-Q-3+\nu-2B_\nu$\\
\bottomrule
\end{tabular}
\end{center}
\end{corollary}

For every odd $r\ge 3$ and every $i$ there is a $j$ with
$rj\not\equiv i\pmod 3$, so for $q\not\equiv 2\pmod 3$ four-valued
decimations $d_{i,j}$ exist for every $r$. The exceptional case
$rj\equiv i\pmod 3$ occurs if and only if $3\nmid r$.

\begin{theorem}[equivalence classes]\label{thm:classes}
We take $i,i'$ modulo $3r$ and $j,j'$ modulo $3$.
\begin{enumerate}[label=\textup{(\alph*)}]
\item $d_{i,j}$ and $d_{i',j'}$ are equivalent if and only if
$(i',j')=\pm(i,j)$, or $3\nmid i+rj$ and $(i',j')=\pm(i+rj,-j)$.
\item The decimations $d_{i,j}$ with $rj\not\equiv i\pmod 3$ form exactly
$\varphi(3r)/2$ equivalence classes. If $3\nmid r$, those with
$rj\equiv i\pmod 3$ form exactly $\varphi(3r)/4$ further classes.
\end{enumerate}
\end{theorem}

Here $\varphi$ is Euler's function. Theorem~\ref{thm:classes} is proved in
Section~\ref{sec:classes}, and the following two consequences in
Section~\ref{sec:known}.

\begin{corollary}\label{cor:op5}
Let $r\ge 3$ be odd and $q\not\equiv 2\pmod 3$. Over $\F_{q^{3r}}$ the
decimations $d_{i,j}$ with four-valued cross-correlation form exactly
$\varphi(3r)/2$ equivalence classes, and none of them is equivalent to a
decimation of the families \textup{(N)}, \textup{(H)}, \textup{(Z)}. In
particular, for every prime $p$ there are infinitely many $n$ with such
decimations: $n=3re$ with $e$ arbitrary if $p=3$ or $p\equiv 1\pmod 3$, and
$e$ even if $p\equiv 2\pmod 3$.
\end{corollary}

\begin{corollary}\label{cor:count}
Let $p$ be prime and $m\ge3$ odd. Write $m=3^\beta m'$ with $3\nmid m'$.
For each divisor $r>1$ of $m$, set $e=2m/r$ and $q=p^e$.
These choices give all admissible pairs $(q,r)$ with $q^{3r}=p^{6m}$.
As $r$ ranges over these divisors, the four-valued decimations
$d_{i,j}$ over $\F_{p^{6m}}$ form exactly
\[
\mathcal N(m)=\frac12\sum_{\substack{r\mid m\\r>1}}\varphi(3r)
=\frac{3m-m'}{2}-1\ge m-1
\]
equivalence classes. None contains a decimation from
\textup{(N)}, \textup{(H)} or \textup{(Z)}.
\end{corollary}

For example, $\mathcal N(3)=3$, $\mathcal N(5)=4$, $\mathcal N(9)=12$ and
$\mathcal N(15)=19$, for $n=18$, $30$, $54$ and $90$. For these $n$ the
families (N) and (Z) are empty, since $n\equiv 2\pmod 4$ and $n/3$ is even.

If $q\equiv2\pmod 3$, every $d_{i,j}$ is five-valued.
Section~\ref{sec:known} compares the construction with earlier results.
For $r=3$, the $d_{i,j}$ are equivalent to Kasami-type decimations
over $\F_{q^9}$. In characteristic two, the possible values and
rank distribution were known \cite{Kas71,Luo}, as were the complete
distributions of all three classes for $q=2$ \cite{JH,JHK,BM10}. For $(q,r)=(3,3)$,
Starodubtsev and Myshko \cite{SM23} reported the correlation values
of equivalent decimations without their frequencies.
For $p=2$ and $r\ge5$, Proposition~\ref{prop:kasami} rules out
equivalence to Kasami-type decimations.
For $q=3$, the distribution in Corollary~\ref{cor:four} coincides
with that of (Z) \cite[Theorem~5(2)]{HL}, although the decimations
are inequivalent.

The exponents $q^i+1$ and $Q^j+q^iQ^{-j}$ also occur in the planar
binomials of Zha, Kyureghyan and Wang \cite{ZKW} and Bierbrauer
\cite{Bie}, and in the binary APN binomials of \cite{BCFL,BCL}. Adapting Bierbrauer's method, we show that for
odd $p$ and $\Nm(c)=1$, the binomial $f_c$ of \cite{ZKW,Bie} is planar exactly when
$c\notin G_0$, where $G_0$ is a subgroup of $\ker\Nm$
(Proposition~\ref{prop:planar}).

Langevin \cite{Lan07} computed the spectra for $p=2$ and $n\le25$.
We reduce the evaluation of $W_d(a)$ to a count of absolute points
(Proposition~\ref{prop:niho}). For $\Nm(a)\ne1$, Kestenband's theorem
\cite{DD} then gives the possible values of $W_d(a)$.
For $\Nm(a)=1$, we identify all $a$ for which $W_d(a)=Q^2$
and evaluate $W_d(1)$. The first two power moments then determine
the remaining frequencies for all admissible parameters.
We also count the equivalence classes and prove that none meets
\textup{(N)}, \textup{(H)} or \textup{(Z)}.

\subsection{Method}
Section~\ref{sec:niho} shows that $W_d(a)=Q\,(M(a)-Q-1)$, where $M(a)$ is
the number of points $[y]$ of the projective plane
$\PF=F^*/K^*\cong\mathrm{PG}(2,Q)$ with $H_a(y,y)=0$ for the
$\sigma$-sesquilinear form
$H_a(y,z)=\T\bigl(y\,\sigma(\tau(z))-a\,y\,\sigma(z)\bigr)$, $\T$ being the
trace of $F/K$. So $M(a)$ is the number of absolute points of $H_a$, and
of a correlation of $\mathrm{PG}(2,Q)$ when $H_a$ is non-degenerate. The form
$H_a$ is degenerate if and only if $\Nm(a)=1$. Geometric descriptions of the cross-correlation of $m$-sequences
go back to Games \cite{Gam86a,Gam86b}, who related the three-valued
cross-correlation of binary $m$-sequences to quadrics in $\mathrm{PG}(n-1,2)$.

The absolute points of a non-degenerate form with a non-trivial
companion automorphism form a $\sigma$-conic. D'haeseleer and
Durante \cite[Section~5]{DD} summarise Kestenband's results on
these sets \cite{Kes1,Kes2,Kes3,Kes4,Kes5}. For our forms, the
results in \cite[Theorems~18 and~19]{DD} give
\[
\Nm(a)\ne1\quad\Longrightarrow\quad
M(a)\in\{Q+1,\,Q+1\pm q^{(r+1)/2}\}.
\]
By Proposition~\ref{prop:niho}, this is equivalent to
$W_d(a)\in\{0,\pm q^{(3r+1)/2}\}$ for $\Nm(a)\ne1$.
We prove this part of Theorem~\ref{thm:main} in
Section~\ref{sec:nondeg} by a self-contained descent argument for the
radical of a quadratic form over $\F_q$ (Lemma~\ref{lem:descent}).
The quadratic-form method also occurs in the study of cyclic codes
whose non-zeros have Gold-type exponents \cite{LY16,Luo,LF08,LLX,LTW10,ZHJYC}.

For $\Nm(a)=1$, we use a pencil of lines and an explicit map
$\rho\colon\PT\to\PF$ from the projective line to the projective plane (Section~\ref{sec:deg}). We obtain
$W_d(1)=Q^2(\nu-1)$ and identify the $Q+1-\nu$ elements
$a\in\ker\Nm\setminus\{1\}$ for which $W_d(a)=Q^2$.
All these elements lie in $G_0$.
Here $\nu$ counts the solutions of
$1+v+v\tau(v)=0$ with $\tau(v)=\sigma(v)$.
They lie in $\F_q$ for non-exceptional pairs and in $\F_{q^3}$
for exceptional pairs (Lemma~\ref{lem:nv}).
Proposition~\ref{prop:raddeg} gives the dimensions of the radicals.

\section{Preliminaries}\label{sec:prelim}

\subsection{Notation}
We keep the notation $p$, $q=p^e$, $r$, $Q$, $F$, $K$, $n$, $N$, $\theta$,
$i$, $j$ of Section~\ref{sec:intro} and put $\delta=\gcd(2,q-1)$,
\[
\kappa_1=q^i+1,\qquad \kappa_2=q^iQ^j+1=q^{\,i+rj}+1,\qquad
R=q^{(3r+1)/2},
\]
so that \eqref{eq:defd} reads $d\kappa_1\equiv\kappa_2\pmod N$ and
$R^2=qQ^3$. Let
\[
\sigma\colon F\to F,\quad \sigma(x)=x^{q^i},\qquad
\tau\colon F\to F,\quad \tau(x)=x^{Q^j}.
\]
Since $\gcd(i,3r)=1$, $\sigma$ generates $\Gal(F/\F_q)$, which is cyclic of
order $3r$, and $\tau$ generates $\Gal(F/K)$, of order $3$. The two
automorphisms commute, $\sigma(K)=K$, and $\sigma|_K$ generates
$\Gal(K/\F_q)$, a group of odd order $r$; hence
\begin{equation}\label{eq:fixsigma2}
\{x\in K:\ \sigma^2(x)=x\}=\F_q .
\end{equation}
We write
\[
\T(x)=x+\tau(x)+\tau^2(x),\qquad \Nm(x)=x\,\tau(x)\,\tau^2(x)\qquad(x\in F)
\]
for the trace and the norm of $F/K$; both commute with $\sigma$. Further
$\Tr_K$ and $\Tr_{K/\F_q}$ are the traces from $K$ to $\F_p$ and to $\F_q$,
so $\Tr=\Tr_K\circ\T$, and
\[
\psi_K(x)=\omega^{\Tr_K(x)}\ (x\in K),\qquad
\psi_q(x)=\omega^{\Tr_{\F_q/\F_p}(x)}\ (x\in\F_q),\qquad
\psi_K=\psi_q\circ\Tr_{K/\F_q}.
\]
The symmetric $K$-bilinear form $(x,y)\mapsto\T(xy)$ on $F$ is
non-degenerate. For $S\subseteq F$ let
$S^\perp=\{x\in F:\T(xs)=0 \text{ for all } s\in S\}$; if $S$ is a
$K$-subspace, $\dim_KS^\perp=3-\dim_KS$. By Hilbert's Theorem~90, an element
$b\in F$ has $\Nm(b)=1$ if and only if $b=\tau(y)/y$ for some $y\in F^*$,
and $y$ is unique up to a factor in $K^*$.

The group $\PF=F^*/K^*$ is cyclic of order $\theta$; we write $[y]$ for the
class of $y\in F^*$. It is the point set of the projective plane
$\mathrm{PG}(2,Q)$ of the $3$-dimensional $K$-vector space $F$.

\subsection{Arithmetic of the exponent}

\begin{lemma}\label{lem:arith}
\begin{enumerate}[label=\textup{(\alph*)}]
\item $\gcd(\kappa_1,N)=\gcd(\kappa_2,N)=\delta$.
\item $\gcd(\kappa_1,Q-1)=\delta$ and
$\gcd(\kappa_1,\theta)=\gcd(\kappa_2,\theta)=1$.
\item The congruence $d\kappa_1\equiv\kappa_2\pmod N$ has exactly $\delta$
solutions modulo $N$. Exactly one of them satisfies $d\equiv 1\pmod{q-1}$.
This solution satisfies $\gcd(d,N)=1$ and $d\equiv 1\pmod{Q-1}$.
\item Let $p$ be odd. The two solutions differ by $N/2$. The solution that
is not normalised is coprime to $N$ if and only if $q\equiv 1\pmod 4$. If
$e$ is odd, the normalised solution is the only one with
$d\equiv 1\pmod{p-1}$; if $e$ is even, both solutions satisfy
$d\equiv 1\pmod{p-1}$.
\end{enumerate}
\end{lemma}

\begin{proof}
(a) Let $c\in\{i,\,i+rj\}$ and let $s$ be an odd prime dividing $q^c+1$ and
$N$. Then $q^{2c}\equiv q^{3r}\equiv 1\pmod s$, so the order of $q$
modulo $s$ divides $\gcd(2c,3r)$, which divides $c$ as $3r$ is odd. Hence
$q^c+1\equiv 2\pmod s$, a contradiction. So $\gcd(q^c+1,N)$ is a
power of $2$, and it is $1$ if $q$ is even. Let $q$ be odd. Then
$N/(q-1)=\sum_{u<3r}q^u$ is odd, so $v_2(N)=v_2(q-1)$, where $v_2$ is the
$2$-adic valuation. If $q\equiv 3\pmod 4$ then $v_2(N)=1$; if
$q\equiv 1\pmod 4$ then $q^c+1\equiv 2\pmod 4$. In both cases
$\gcd(q^c+1,N)=2$.

(b) $Q-1$ and $\theta$ divide $N$, so the three gcds divide $\delta$. If $q$
is odd, $\kappa_1$ and $Q-1$ are even; and $\theta$ is always odd.

(c) Let $q$ be even. Then $\kappa_1$ is invertible modulo $N$, the solution
$d\equiv\kappa_2\kappa_1^{-1}$ is unique and coprime to $N$, and
$d\equiv 1\pmod{q-1}$ because $\kappa_1\equiv\kappa_2\equiv 2\pmod{q-1}$.
Let $q$ be odd. By (a) the congruence is equivalent to
$d\,(\kappa_1/2)\equiv\kappa_2/2\pmod{N/2}$ with $\kappa_1/2$,
$\kappa_2/2$ coprime to $N/2$, as $\gcd(\kappa_1,N)=\gcd(\kappa_2,N)=2$.
So there are two solutions $d_0$,
$d_0+N/2$ modulo $N$, both coprime to $N/2$. Modulo $q-1$ the congruence
reads $2d\equiv 2$, so every solution is $\equiv 1\pmod{(q-1)/2}$. As
$N/(q-1)$ is odd, $N/2\equiv(q-1)/2\pmod{q-1}$; hence exactly one solution
$d$ is $\equiv 1\pmod{q-1}$. It is odd and coprime to $N/2$, so
$\gcd(d,N)=1$.

For all $q$: modulo $Q-1$ we have $\kappa_2\equiv q^i+1=\kappa_1$, hence
$(d-1)\kappa_1\equiv 0$ and, by (b), $d\equiv 1\pmod{(Q-1)/\delta}$. For
$q$ odd, $d-1$ is divisible by $q-1$ and by $(Q-1)/2$, and
$(Q-1)/(q-1)=\sum_{u<r}q^u$ is odd because $r$ is odd; hence $(Q-1)\mid d-1$.

(d) Since $d$ is odd and $\gcd(d+N/2,N/2)=1$,
\[
\gcd(d+N/2,N)=1
\iff 2\mid N/2
\iff 4\mid(q-1).
\]
Next, $\frac{q-1}{2}=\frac{p-1}{2}\cdot\frac{q-1}{p-1}$ and
$\frac{q-1}{p-1}=\sum_{u<e}p^u\equiv e\pmod 2$. If $e$ is even,
$N/2\equiv\frac{q-1}{2}\equiv 0\pmod{p-1}$, and both solutions are
$\equiv 1\pmod{p-1}$. If $e$ is odd, $N/2\equiv\frac{p-1}{2}\pmod{p-1}$, so
only the normalised solution is $\equiv 1\pmod{p-1}$.
\end{proof}

\begin{remark}\label{rem:norm}
For $p$ odd, Lemma~\ref{lem:arith}(d) shows that the condition
$d\equiv 1\pmod{p-1}$ singles out the normalised solution only if $e$ is
odd. If $q\equiv 1\pmod 4$, the other solution
$d+N/2$ is also a decimation, but Theorem~\ref{thm:main} does not apply
to it: as $N/2\equiv(Q-1)/2\pmod{Q-1}$, it is not $\equiv 1\pmod{Q-1}$.
By Helleseth's criterion \cite[Theorem~4.2]{Hel76}, the Weil sums of a
decimation $d'$ are all rational integers if and only if
$d'\equiv 1\pmod{p-1}$. So, by Lemma~\ref{lem:arith}(d), the Weil sums of
$d+N/2$ are all integers if $e$ is even, and not all rational if $e$ is
odd, for instance for $(q,r,i,j)=(5,3,1,1)$. In the latter case $d+N/2$ is
at least five-valued, because over a field other than $\F_5$ every
decimation with at most four values has rational Weil sums
\cite[Theorems~1.2, 1.4 and~1.5]{KW}.
\end{remark}

\section{The reduction to absolute points}\label{sec:niho}

For $a\in F$ define $H_a\colon F\times F\to K$ by
\begin{equation}\label{eq:Ha}
H_a(y,z)=\T\bigl(y\,\sigma(\tau(z))-a\,y\,\sigma(z)\bigr)
=\T\bigl(y\,\sigma(\tau(z)-bz)\bigr),\qquad b=\sigma^{-1}(a).
\end{equation}
$H_a$ is biadditive, and for $\lambda,\mu\in K$
\begin{equation}\label{eq:sesq}
H_a(\lambda y,\mu z)=\lambda\,\sigma(\mu)\,H_a(y,z),
\end{equation}
so $H_a$ is a $\sigma|_K$-sesquilinear form on the $K$-vector space $F$.
The condition $H_a(y,y)=0$ depends only on $[y]\in\PF$. Put
\[
M(a)=\#\{[y]\in\PF:\ H_a(y,y)=0\}.
\]

\begin{proposition}\label{prop:niho}
For every $a\in F$ we have $W_d(a)=Q\,\bigl(M(a)-Q-1\bigr)$. In particular
$W_d(a)\in\Z$.
\end{proposition}

\begin{proof}
Every $x\in F^*$ is $x=\lambda u$ with $\lambda\in K^*$ and $u$ in a set of
representatives of $\PF$. Since $d\equiv 1\pmod{Q-1}$, we have
$\lambda^d=\lambda$ and
$\Tr(x^d-ax)=\Tr_K\bigl(\lambda\,\T(u^d-au)\bigr)$. For $c\in K$ the sum
$\sum_{\lambda\in K^*}\psi_K(\lambda c)$ is $Q-1$ if $c=0$ and $-1$
otherwise. Hence
\[
W_d(a)=1+\sum_{[u]\in\PF}\ \sum_{\lambda\in K^*}
\psi_K\bigl(\lambda\,\T(u^d-au)\bigr)=1-\theta+Q\,M'(a),
\]
where $M'(a)$ is the number of $[u]\in\PF$ with $\T(u^d-au)=0$; this
condition depends only on $[u]$, as
$\T((\lambda u)^d-a\lambda u)=\lambda\,\T(u^d-au)$. The map
$[y]\mapsto[y\sigma(y)]=[y^{\kappa_1}]$ is a bijection of the cyclic group
$\PF$, because $\gcd(\kappa_1,\theta)=1$. For $u=y\sigma(y)$,
\eqref{eq:defd} gives $u^d=y^{\kappa_2}=y\,\sigma(\tau(y))$, hence
$\T(u^d-au)=H_a(y,y)$. Therefore $M'(a)=M(a)$ and
$W_d(a)=1-\theta+QM(a)=Q(M(a)-Q-1)$.
\end{proof}

The first step of the proof uses only $d\equiv 1\pmod{Q-1}$: for every such
$d$ it gives $W_d(a)=Q\,(M'(a)-Q-1)$, which we use for the family (Z) in
Section~\ref{sec:known}. It is the first step of Niho's theorem for exponents
$d\equiv 1\pmod{p^{n/2}-1}$ \cite{Niho}, \cite{Ros}, \cite[Lemma~4]{HL}.

\begin{lemma}\label{lem:degeneracy}
Let $a\in F^*$ and $b=\sigma^{-1}(a)$. If $\Nm(a)=1$, there is $z\in F^*$
with $\tau(z)=bz$, and then $H_a(y,z)=0$ for all $y\in F$. If
$\Nm(a)\ne 1$, then $H_a$ is non-degenerate on both sides: $H_a(y,z)=0$ for
all $z$ implies $y=0$, and $H_a(y,z)=0$ for all $y$ implies $z=0$.
\end{lemma}

\begin{proof}
$\Nm(a)=\sigma(\Nm(b))$, so $\Nm(a)=1$ if and only if $\Nm(b)=1$, and by
Hilbert~90 if and only if $\tau(z)=bz$ for some $z\ne 0$; then
$H_a(y,z)=0$ by \eqref{eq:Ha}. Let $\Nm(a)\ne 1$. Then the $K$-linear map
$z\mapsto\tau(z)-bz$ is injective, hence bijective. If $H_a(y,z)=0$ for all
$y$, then $\sigma(\tau(z)-bz)=0$ by non-degeneracy of the trace form, so
$z=0$. If $H_a(y,z)=0$ for all $z$, then $\T(yw)=0$ for all $w\in F$, so
$y=0$.
\end{proof}

\section{Non-degenerate forms}\label{sec:nondeg}

\subsection{Quadratic forms over \texorpdfstring{$\F_q$}{F\_q}}

For $a\in F^*$ and $\lambda\in K^*$ define
\[
\Phi_\lambda\colon F\to\F_q,\quad
\Phi_\lambda(y)=\Tr_{K/\F_q}\bigl(\lambda H_a(y,y)\bigr),\qquad
S_\lambda=\sum_{y\in F}\psi_q(\Phi_\lambda(y))
=\sum_{y\in F}\psi_K(\lambda H_a(y,y)).
\]
By \eqref{eq:sesq}, $\Phi_\lambda$ is a quadratic form on the
$\F_q$-vector space $F$ of dimension $3r$, with polar form
\begin{equation}\label{eq:polar}
B_\lambda(y,z)=\Phi_\lambda(y+z)-\Phi_\lambda(y)-\Phi_\lambda(z)
=\Tr_{K/\F_q}\bigl(\lambda\,(H_a(y,z)+H_a(z,y))\bigr).
\end{equation}

\begin{lemma}\label{lem:WS}
Let $a\in F^*$.
\begin{enumerate}[label=\textup{(\alph*)}]
\item $W_d(a)=\dfrac{1}{Q-1}\displaystyle\sum_{\lambda\in K^*}S_\lambda$.
\item $S_{\lambda\mu\sigma(\mu)}=S_\lambda$ for all $\lambda,\mu\in K^*$.
\item If $p=2$ then $W_d(a)=S_1$. If $p$ is odd and $\gamma$ is a
non-square of $\F_q$, then $W_d(a)=\frac12(S_1+S_\gamma)$ and
$\Phi_\gamma=\gamma\Phi_1$.
\end{enumerate}
\end{lemma}

\begin{proof}
(a) The number of $y\in F$ with $H_a(y,y)=0$ is $1+(Q-1)M(a)$, and by
orthogonality of the characters of $K$ it is also
$Q^2+\frac1Q\sum_{\lambda\in K^*}S_\lambda$. Hence
$(Q-1)(M(a)-Q-1)=\frac1Q\sum_{\lambda\ne 0}S_\lambda$; now use
Proposition~\ref{prop:niho}.

(b) Substitute $y\mapsto\mu y$ in $S_\lambda$ and use \eqref{eq:sesq}.

(c) The elements $\mu\sigma(\mu)=\mu^{\kappa_1}$, $\mu\in K^*$, form the
subgroup of index $\gcd(\kappa_1,Q-1)=\delta$ of $K^*$. If $p=2$ all
$S_\lambda$ are equal and (a) gives $W_d(a)=S_1$. If $p$ is odd, $S_\lambda$
equals $S_1$ for the squares and $S_\gamma$ for the non-squares $\lambda$,
for any non-square $\gamma$ of $K$. A non-square $\gamma$ of $\F_q$ is a
non-square of $K$, since $(Q-1)/(q-1)$ is odd and so
$\gamma^{(Q-1)/2}=(-1)^{(Q-1)/(q-1)}=-1$. Finally $\Phi_\gamma=\gamma\Phi_1$
because $\Tr_{K/\F_q}$ is $\F_q$-linear.
\end{proof}

We use the following standard facts on quadratic forms.

\begin{lemma}\label{lem:gauss}
Let $V$ be an $\F_q$-vector space of dimension $\ell$, $\Phi\colon V\to\F_q$ a
quadratic form with polar form $B$, $V^\perp$ the radical of $B$,
$k=\dim_{\F_q}V^\perp$ and $S(\Phi)=\sum_{y\in V}\psi_q(\Phi(y))$.
\begin{enumerate}[label=\textup{(\alph*)}]
\item $|S(\Phi)|^2=q^\ell\sum_{z\in V^\perp}\psi_q(\Phi(z))$.
\item Let $q$ be even. Then $S(\Phi)\in\Z$ and $\ell-k$ is even. If
$\Tr_{\F_q/\F_2}(\Phi(z))=1$ for some $z\in V^\perp$ then $S(\Phi)=0$;
otherwise $S(\Phi)=\pm q^{(\ell+k)/2}$.
\item Let $q$ be odd and $\eta$ the quadratic character of $\F_q$. Then
$S(c\,\Phi)=\eta(c)^{\ell-k}S(\Phi)$ for $c\in\F_q^*$, and
$S(\Phi)=\pm q^{(\ell+k)/2}$ if $\ell-k$ is even.
\end{enumerate}
\end{lemma}

\begin{proof}
(a) $|S(\Phi)|^2=\sum_{y,z}\psi_q(\Phi(y+z)-\Phi(y))
=\sum_z\psi_q(\Phi(z))\sum_y\psi_q(B(y,z))$, and the inner sum is $q^\ell$ if
$z\in V^\perp$ and $0$ otherwise.

(b) $\psi_q$ takes the values $\pm 1$. The form $B$ is alternating, so it
induces a non-degenerate alternating form on $V/V^\perp$, and $\ell-k$ is even.
On $V^\perp$ the map $\Phi$ is additive, so $z\mapsto\psi_q(\Phi(z))$ is a
character of $V^\perp$; its sum is $q^k$ if it is trivial and $0$ otherwise.
Now use (a).

(c) $\Phi$ is equivalent to a diagonal form $\sum_{u\le \ell-k}c_uy_u^2$ with
$c_u\ne 0$ \cite[Chapter~6]{LN}. Let $G(c)=\sum_{t\in\F_q}\psi_q(ct^2)$
for $c\in\F_q^*$. Then $G(c)=\eta(c)G(1)$ and
$S(\Phi)=q^k\prod_uG(c_u)$, hence the first claim. By (a),
$|G(1)|^2=q$, and $\overline{G(1)}=\eta(-1)G(1)$, so $G(1)^2=\eta(-1)q$;
this gives the second claim.
\end{proof}

\subsection{The radical}

For $a\in F^*$ let $\Rad_a$ be the radical of the polar form $B_1$ of
$\Phi_1$, and $k(a)=\dim_{\F_q}\Rad_a$.

\begin{lemma}\label{lem:rad}
For $y\in F$ the following are equivalent:
\begin{enumerate}[label=\textup{(\roman*)}]
\item $y\in\Rad_a$;
\item $H_a(y,z)+\sigma\bigl(H_a(z,y)\bigr)=0$ for all $z\in F$;
\item $L_a(y)=0$, where
$L_a(y)=\tau^{-1}(y)+\sigma^2(\tau(y))-a\,y-\sigma(a)\,\sigma^2(y)$.
\end{enumerate}
\end{lemma}

\begin{proof}
Write $H=H_a$. For $\mu\in K$, by \eqref{eq:polar}, \eqref{eq:sesq} and the
invariance of $\Tr_{K/\F_q}$ under $\sigma$,
\[
B_1(y,\mu z)=\Tr_{K/\F_q}\bigl(\sigma(\mu)H(y,z)+\mu H(z,y)\bigr)
=\Tr_{K/\F_q}\Bigl(\sigma(\mu)\bigl[H(y,z)+\sigma(H(z,y))\bigr]\Bigr).
\]
As the trace form of $K/\F_q$ is non-degenerate, (i) and (ii) are
equivalent. Using that $\T$ is invariant under $\tau$ and commutes with
$\sigma$,
\[
H(y,z)+\sigma(H(z,y))
=\T\Bigl(\sigma(z)\bigl[\tau^{-1}(y)+\sigma^2(\tau(y))-a\,y
-\sigma(a)\,\sigma^2(y)\bigr]\Bigr)=\T\bigl(\sigma(z)L_a(y)\bigr),
\]
and this vanishes for all $z$ if and only if $L_a(y)=0$.
\end{proof}

So $\Rad_a$ is the kernel of the $q$-linearised map $L_a$.

\begin{lemma}\label{lem:descent}
Let $\Nm(a)\ne 1$ and $H=H_a$.
\begin{enumerate}[label=\textup{(\alph*)}]
\item Elements of $\Rad_a$ that are linearly independent over $\F_q$ are
linearly independent over $K$. In particular $k(a)\le 3$.
\item For $y,y'\in\Rad_a$ we have $H(y,y')\in\F_q$ and $H(y',y)=-H(y,y')$.
\item If $k(a)=3$, then $p=2$ and $\Tr_{\F_q/\F_2}(\Phi_1(y))=1$ for some
$y\in\Rad_a$.
\end{enumerate}
\end{lemma}

\begin{proof}
(a) Suppose not, and choose $y_1,\dots,y_w\in\Rad_a$, linearly independent
over $\F_q$, and $\lambda_1,\dots,\lambda_w\in K$, not all zero, with
$\sum_u\lambda_uy_u=0$ and $w$ minimal. Then all $\lambda_u\ne 0$, $w\ge 2$,
and we may assume $\lambda_1=1$. For every $z\in F$, by \eqref{eq:sesq} and
Lemma~\ref{lem:rad}(ii),
\[
0=\sum_u\lambda_uH(y_u,z)=-\sum_u\lambda_u\,\sigma\bigl(H(z,y_u)\bigr)
=-\sigma\Bigl(H\bigl(z,\textstyle\sum_u\sigma^{-2}(\lambda_u)y_u\bigr)\Bigr).
\]
By Lemma~\ref{lem:degeneracy}, $\sum_u\sigma^{-2}(\lambda_u)y_u=0$.
Subtracting, $\sum_{u\ge 2}(\lambda_u-\sigma^{-2}(\lambda_u))y_u=0$. By
minimality all coefficients vanish, so $\lambda_u\in\F_q$ by
\eqref{eq:fixsigma2}, contradicting the independence over $\F_q$. Finally
$\dim_KF=3$.

(b) By Lemma~\ref{lem:rad}(ii),
\[
H(y,y')=-\sigma(H(y',y))\qquad\text{and}\qquad H(y',y)=-\sigma(H(y,y')).
\]
Hence $H(y,y')=\sigma^2(H(y,y'))$, so $H(y,y')\in\F_q$ by
\eqref{eq:fixsigma2}, and then $H(y',y)=-H(y,y')$.

(c) Let $y_1,y_2,y_3$ be an $\F_q$-basis of $\Rad_a$; by (a) it is a
$K$-basis of $F$. By (b) the matrix $C=(c_{uv})$, $c_{uv}=H(y_u,y_v)$, has
entries in $\F_q$ and $c_{vu}=-c_{uv}$. It is invertible: if
$\sum_vc_{uv}x_v=0$ for all $u$ with $(x_1,x_2,x_3)\in\F_q^3$ non-zero, then
$y^*=\sum_vx_vy_v\ne 0$ satisfies $H(y_u,y^*)=0$ for all $u$, hence
$H(z,y^*)=0$ for all $z\in F$, contradicting Lemma~\ref{lem:degeneracy}. If
$p$ is odd, $C$ is skew-symmetric of odd size, so $\det C=0$, a
contradiction. Hence $p=2$ and $C$ is symmetric. If its diagonal vanished,
$C$ would be alternating of odd size, hence singular. So $c_{uu}\ne 0$ for
some $u$, and for $x\in\F_q$,
$\Phi_1(xy_u)=\Tr_{K/\F_q}(x^2c_{uu})=r\,x^2c_{uu}=x^2c_{uu}$, which runs
through $\F_q$; so $\Tr_{\F_q/\F_2}(\Phi_1(xy_u))=1$ for a suitable $x$.
\end{proof}

Let $\Nm(a)\ne 1$. By Lemma~\ref{lem:rad}(ii), $\Rad_a$ is the set of fixed
vectors of the bijective $\sigma^2$-semilinear map $\chi$ defined by
$H(\chi(y),z)=-\sigma(H(z,y))$, and (a) is the classical fact that
$\F_q$-independent fixed vectors of such a map are $K$-independent. The map
$\chi$ induces the collineation with companion automorphism $\sigma^2$ that
Kestenband attaches to the correlation \cite[Theorems~18 and~19]{DD}.

\begin{proposition}\label{prop:nondeg}
If $a\in F^*$ and $\Nm(a)\ne 1$, then $W_d(a)\in\{0,\,R,\,-R\}$, where
$R=q^{(3r+1)/2}$.
\end{proposition}

\begin{proof}
Apply Lemma~\ref{lem:gauss} to $V=F$, $\ell=3r$, $\Phi=\Phi_1$, $k=k(a)$.
Let $p=2$. Then $W_d(a)=S(\Phi)$ by Lemma~\ref{lem:WS}(c), $k$ is odd, and
$k\le 3$ by Lemma~\ref{lem:descent}(a). If $k=3$,
Lemma~\ref{lem:descent}(c) gives $S(\Phi)=0$. If $k=1$ then
$S(\Phi)\in\{0,\pm q^{(3r+1)/2}\}$.
Let $p$ be odd. By Lemmas~\ref{lem:WS}(c) and~\ref{lem:gauss}(c),
$W_d(a)=\frac12\bigl(1+(-1)^{3r-k}\bigr)S(\Phi)$. This is $0$ if $k$ is
even. If $k$ is odd, then $k=1$ by Lemma~\ref{lem:descent}(a),(c), and
$W_d(a)=S(\Phi)=\pm q^{(3r+1)/2}$.
\end{proof}

The proof shows more: for $\Nm(a)\ne 1$ and $p$ odd, $W_d(a)=0$ if and only
if
$k(a)\in\{0,2\}$, and $W_d(a)=\pm R$ if and only if $k(a)=1$; for $p=2$,
$k(a)\in\{1,3\}$, and $W_d(a)=0$ if $k(a)=3$.

Propositions~\ref{prop:niho} and~\ref{prop:nondeg} give
$M(a)\in\{Q+1,\,Q+1\pm q^{(r+1)/2}\}$ when $\Nm(a)\ne1$.
The same three possible counts apply to any non-degenerate sesquilinear form
$H$ on $\F_Q^3$ with companion automorphism
$\alpha(x)=x^{q^m}$, where $\gcd(m,r)=1$.
Indeed, $\alpha^2$ has fixed field $\F_q$ in $K$, and
$\gcd(q^m+1,Q-1)=\delta$ by the argument of Lemma~\ref{lem:arith}(a).
Let $M$ count the absolute points of $H$.
Replacing $H_a$ by $H$ and $W_d(a)$ by $Q(M-Q-1)$, we can repeat
the proofs of Lemmas~\ref{lem:WS} and~\ref{lem:descent} and
Proposition~\ref{prop:nondeg}. Of Lemma~\ref{lem:rad}, we need only
the equivalence of (i) and (ii), whose proof applies to $H$ unchanged.

This recovers Kestenband's theorem for both odd and even $q$
\cite[Theorems~18 and~19]{DD}, including the case where $Q$ is a square.
In the notation of \cite{DD}, the correlations act on
$\mathrm{PG}(2,q^{2n+1})$ with $\gcd(m,2n+1)=1$.
For $H_a$ we have $2n+1=r$ and $m\equiv i\pmod r$.

\section{Degenerate forms}\label{sec:deg}

We now consider the case $\Nm(a)=1$. We determine $W_d(1)$ and identify and count the elements $a\ne 1$ of norm $1$ for which $W_d(a)=Q^2$.

Let $T_0=\ker\T$. It is a $K$-subspace of dimension $2$, $T_0=\{1\}^\perp$,
$T_0=\{\tau(s)-s:\ s\in F\}$ and $\sigma(T_0)=T_0$. Let
$\PT=(T_0\setminus\{0\})/K^*$; it has $Q+1$ elements $[t]$. For $g\in F^*$
define
\[
G_g(s)=\T\bigl(g\,s\,\sigma(\tau(s)-s)\bigr)\quad(s\in F),\qquad
M_g=\#\{[s]\in\PF:\ G_g(s)=0\}.
\]
Since $G_g(\lambda s)=\lambda\sigma(\lambda)G_g(s)$ and
$G_{\lambda g}=\lambda G_g$ for $\lambda\in K^*$, the number $M_g$ is well
defined and depends only on $[g]$.

\begin{lemma}\label{lem:normalform}
Let $\Nm(a)=1$, $b=\sigma^{-1}(a)$, choose $y_0\in F^*$ with
$\tau(y_0)=b\,y_0$, and put $g=y_0\,\sigma(\tau(y_0))$. Then
$H_a(y_0s,y_0s)=G_g(s)$ for all $s\in F$, hence $M(a)=M_g$. The class $[g]$
depends only on $a$, and $a\mapsto[g]$ is a bijection from $\ker\Nm$ onto
$\PF$ that maps $1$ to $[1]$.
\end{lemma}

\begin{proof}
For $y=y_0s$ we have $\tau(y)-by=\tau(y_0)(\tau(s)-s)$, so by \eqref{eq:Ha}
\[
H_a(y_0s,y_0s)
=\T\bigl(y_0s\,\sigma(\tau(y_0))\,\sigma(\tau(s)-s)\bigr)=G_g(s).
\]
Replacing $y_0$ by $\lambda y_0$, $\lambda\in K^*$, multiplies $g$ by
$\lambda\sigma(\lambda)\in K^*$. The map $a\mapsto[g]$ is the composition
of the bijections $a\mapsto b$ of $\ker\Nm$, $b\mapsto[y_0]$ (the inverse of
$[y]\mapsto\tau(y)/y$, Hilbert~90) and
$[y_0]\mapsto[y_0^{\kappa_2}]$, which is bijective because
$\gcd(\kappa_2,\theta)=1$. For $a=1$ we get $y_0\in K^*$ and $g\in K^*$.
\end{proof}

All three maps are group isomorphisms, so $a\mapsto[g]$ is an isomorphism
of cyclic groups of order $\theta$.

\begin{lemma}\label{lem:pencil}
For $t\in T_0\setminus\{0\}$ fix $s_t\in F$ with $\tau(s_t)-s_t=t$ and put
$\ell_t=\{[s_t+\mu]:\mu\in K\}$. For $s\in F\setminus K$ we have
$[s]\in\ell_t$ if and only if $\tau(s)-s\in K^*t$. Hence $\ell_t$ depends
only on $[t]$, $|\ell_t|=Q$, and $\PF\setminus\{[1]\}$ is the disjoint union
of the $Q+1$ sets $\ell_t$, $[t]\in\PT$.
\end{lemma}

\begin{proof}
If $s=\lambda(s_t+\mu)$ with $\lambda\in K^*$, $\mu\in K$, then
$\tau(s)-s=\lambda t$. Conversely, if $\tau(s)-s=\lambda t$ then
$s-\lambda s_t\in K$, so $[s]\in\ell_t$. If $[s_t+\mu]=[s_t+\mu']$ then
$s_t+\mu=\lambda(s_t+\mu')$, so $\lambda=1$ because $s_t\notin K$, and
$\mu=\mu'$.
\end{proof}

The sets $\ell_t\cup\{[1]\}$ are the lines through the point $[1]$.

\begin{proposition}\label{prop:Mg}
Let $g\in F^*$.
\begin{enumerate}[label=\textup{(\alph*)}]
\item If $g\notin K$, then $M_g\in\{Q+1,\ 2Q+1\}$.
\item If $g\in K^*$, then $M_g=1+Q\,n_v$, where
\[
n_v=\#\bigl\{[t]\in\PT:\ \tau^2(t)\,\sigma(t)=\tau(t)\,\sigma(\tau(t))\bigr\}.
\]
\end{enumerate}
\end{proposition}

\begin{proof}
The point $[1]$ is always counted. Let $[t]\in\PT$ and $\mu\in K$. Then
\begin{equation}\label{eq:affine}
G_g(s_t+\mu)=\T\bigl(g\,(s_t+\mu)\,\sigma(t)\bigr)=\alpha_t+\mu\,\beta_t,
\qquad \alpha_t=\T\bigl(g\,s_t\,\sigma(t)\bigr),\quad
\beta_t=\T\bigl(g\,\sigma(t)\bigr).
\end{equation}
By Lemma~\ref{lem:pencil}, the count depends only on $[t]$.
Equation~\eqref{eq:affine} gives
\[
\#\{[s]\in\ell_t:G_g(s)=0\}=
\begin{cases}
1 & \text{if } \beta_t\ne0,\\
Q & \text{if } \beta_t=\alpha_t=0,\\
0 & \text{if } \beta_t=0\ne\alpha_t.
\end{cases}
\]

(a) Let $g\notin K$. Then $\beta_t=0$ if and only if
$\sigma(t)\in\{1,g\}^\perp$, a $K$-subspace of dimension $1$ contained in
$T_0$. As $\sigma$ permutes the one-dimensional subspaces of $T_0$, there is
exactly one class $[t_g]\in\PT$ with $\beta_{t_g}=0$. By
Lemma~\ref{lem:pencil}, $M_g=1+Q+\varepsilon$ with $\varepsilon\in\{0,Q\}$.

(b) Let $g\in K^*$. Then $\beta_t=g\,\sigma(\T(t))=0$ for all $t$, and
$\alpha_t=g\,\T(s_t\sigma(t))$, so $M_g=1+Q\cdot\#\{[t]:\T(s_t\sigma(t))=0\}$.
Write $s=s_t$. From $\tau(s)-s=t$ we get $\tau^2(s)-\tau(s)=\tau(t)$ and
$s-\tau^2(s)=\tau^2(t)$. Since $\T(\sigma(t))=0$,
\[
\T(s\,\sigma(t))=\bigl(s-\tau^2(s)\bigr)\sigma(t)
+\bigl(\tau(s)-\tau^2(s)\bigr)\tau(\sigma(t))
=\tau^2(t)\,\sigma(t)-\tau(t)\,\sigma(\tau(t)).\qedhere
\]
\end{proof}

\begin{remark}\label{rem:criterion}
For $g\notin K$ one can take $t_g=\sigma^{-1}\bigl(\tau(g)-\tau^2(g)\bigr)$
and $s_{t_g}=-\sigma^{-1}(\tau(g))$, since
$\T\bigl(g(\tau(g)-\tau^2(g))\bigr)=0$. Hence
\[
M_g=2Q+1\iff
\T\Bigl(g\cdot\sigma^{-1}\bigl(\tau(g)\bigr)\cdot
\bigl(\tau(g)-\tau^2(g)\bigr)\Bigr)=0\qquad(g\notin K).
\]
\end{remark}

\begin{lemma}\label{lem:cubicH90}
Let $L/L_0$ be an extension of finite fields of degree $3$, $\pi$ a
generator of $\Gal(L/L_0)$ and $T_L$ the kernel of the trace of $L/L_0$.
Then $t\mapsto\pi(t)/t$ induces a bijection from $(T_L\setminus\{0\})/L_0^*$
onto
\[
\cV(L,\pi)=\{v\in L:\ 1+v+v\pi(v)=0\}.
\]
In particular $|\cV(L,\pi)|=|L_0|+1$.
\end{lemma}

\begin{proof}
For $t\in L^*$ put $v=\pi(t)/t$; it determines $t$ up to $L_0^*$. Then
$\pi^2(t)=\pi(v)\,v\,t$, so the trace of $t$ is $t\,(1+v+v\pi(v))$, and
$t\in T_L$ if and only if $v\in\cV(L,\pi)$. Conversely let
$v\in\cV(L,\pi)$. Then $v\ne 0$, $\pi(v)=-(1+v)/v$, hence
$1+\pi(v)=-1/v$ and $\pi^2(v)=-(1+\pi(v))/\pi(v)=1/(v\pi(v))$; so $v$
has norm $1$ and $v=\pi(t)/t$ for some $t\in L^*$ by Hilbert~90. Finally
$T_L$ has $|L_0|+1$ one-dimensional subspaces.
\end{proof}

\begin{lemma}\label{lem:nv}
$n_v=\nu(q,r,i,j)$, the number defined in \eqref{eq:nu}.
\end{lemma}

\begin{proof}
By Lemma~\ref{lem:cubicH90} for $(F,K,\tau)$, the map
$[t]\mapsto v=\tau(t)/t$ is a bijection $\PT\to\cV(F,\tau)$. Dividing the
condition in the definition of $n_v$ by $\tau(t)\sigma(t)$ turns it into
$\tau(v)=\sigma(v)$. Hence
\[
n_v=\#\{v\in F:\ 1+v+v\tau(v)=0,\ \ \tau(v)=\sigma(v)\}.
\]
The condition $\tau(v)=\sigma(v)$ says that $v$ is fixed by
$\sigma^{-1}\tau$, which is $x\mapsto x^{q^m}$ with $m\equiv rj-i\pmod{3r}$;
its fixed field is $\F_{q^c}$ with $c=\gcd(rj-i,3r)=\gcd(rj-i,3)$, because
$\gcd(rj-i,r)=1$.

If $rj\not\equiv i\pmod 3$, then $v\in\F_q$, $\tau(v)=v$, and $n_v$ is the
number of roots of $v^2+v+1$ in $\F_q$: one if $p=3$, and otherwise two or
none according as $3$ divides $q-1$ or not.

If $rj\equiv i\pmod 3$, then $v\in E=\F_{q^3}$, and $\tau$ and $\sigma$
agree on $E$, where they generate $\Gal(E/\F_q)$ because $3\nmid i$. So
$n_v=|\cV(E,\sigma|_E)|=q+1$ by Lemma~\ref{lem:cubicH90}.
\end{proof}

For $[t]\in\PT$ put
\[
\rho([t])=\bigl[\tau(t)/\sigma(t)\bigr]=[t]^{Q^j-q^i}\in\PF ;
\]
this does not depend on the choice of $t$, because
$\tau(\lambda t)/\sigma(\lambda t)=(\lambda/\sigma(\lambda))\,\tau(t)/\sigma(t)$
and $\lambda/\sigma(\lambda)\in K^*$ for $\lambda\in K^*$.

\begin{proposition}\label{prop:param}
\begin{enumerate}[label=\textup{(\alph*)}]
\item Let $g\in F^*$ and $[t]\in\PT$. Then $\alpha_t=\beta_t=0$ if and only
if $[g]=\rho([t])$.
\item Let $[g]\ne[1]$. Then $M_g=2Q+1$ if and only if $[g]$ lies in the
image of $\rho$, and then $[g]$ has exactly one preimage. The class $[1]$
has exactly $\nu$ preimages. Hence the number $n_s$ of classes
$[g]\in\PF\setminus\{[1]\}$ with $M_g=2Q+1$ is $Q+1-\nu$.
\end{enumerate}
\end{proposition}

\begin{proof}
(a) Let $s=s_t$, so that $\tau(s)-s=t$. Then $\T(\tau(t))=\T(t)=0$ and, as
$\T$ is invariant under $\tau$,
\[
\T\bigl(s\,\tau(t)\bigr)=\T\bigl(s\,\tau^2(s)\bigr)-\T\bigl(s\,\tau(s)\bigr)=0 .
\]
As $s\notin K$, the elements $1$ and $s$ span a $K$-subspace of dimension
$2$, so $\{1,s\}^\perp=K\tau(t)$. By \eqref{eq:affine}, $\alpha_t=\beta_t=0$
means that $g\,\sigma(t)\in\{1,s\}^\perp$, that is, $[g]=[\tau(t)/\sigma(t)]$.

(b) Let $[g]\ne[1]$. By the proof of Proposition~\ref{prop:Mg}(a) there is
exactly one class $[t_g]\in\PT$ with $\beta_{t_g}=0$, and $M_g=2Q+1$ if and
only if $\alpha_{t_g}=0$. By (a), this holds if and only if $[g]=\rho([t])$
for some $[t]$, and then $[t]=[t_g]$. Next, $\rho([t])=[1]$ means that
$\tau(t)/\sigma(t)$ is fixed by $\tau$, that is,
$\tau^2(t)\,\sigma(t)=\tau(t)\,\sigma(\tau(t))$; by Lemma~\ref{lem:nv} this
holds for exactly $\nu$ classes $[t]$. As $\PT$ has $Q+1$ elements, we get
$n_s=Q+1-\nu$.
\end{proof}

Put $g_0=\gcd(Q^j-q^i,\theta)$, and let $G_0$ be the subgroup of index $g_0$
of the cyclic group $\ker\Nm$ of order $\theta$, that is, the group of
$(Q^j-q^i)$-th powers in $\ker\Nm$.

\begin{lemma}\label{lem:g0}
$g_0=q^2+q+1$ if $(i,j)$ is exceptional, and $g_0=\gcd(3,q-1)$ otherwise.
\end{lemma}

\begin{proof}
As $q$ is prime to $N$, we have
$\gcd(Q^j-q^i,N)=\gcd(q^{|rj-i|}-1,q^{3r}-1)=q^c-1$ with
$c=\gcd(rj-i,3r)=\gcd(rj-i,3)$, as $\gcd(rj-i,r)=1$; and as $\theta\mid N$,
$g_0=\gcd(q^c-1,\theta)$. If $(i,j)$ is exceptional,
then $3\nmid r$, $c=3$ and $g_0=\gcd(q^3-1,\theta)$. Since
$Q\equiv q^{\pm1}$ modulo $q^2+q+1$, the number $q^2+q+1$ divides $\theta$,
and $\theta'=\theta/(q^2+q+1)$ is prime to $q-1$, because
$\theta\equiv 3\pmod{q-1}$ and, if $3\mid q-1$, both $\theta$ and $q^2+q+1$
are exactly divisible by $3$. So
$g_0=\gcd\bigl((q-1)(q^2+q+1),(q^2+q+1)\theta'\bigr)
=(q^2+q+1)\gcd(q-1,\theta')=q^2+q+1$. Otherwise $c=1$ and
$g_0=\gcd(q-1,\theta)=\gcd(3,q-1)$.
\end{proof}

For $p$ odd and $j=2$, the integer $D_0=(Q-1)(Q+q^i+1)$, the group
$G_0=(F^*)^{D_0}$ and its index $g_0$ in $\ker\Nm=(F^*)^{Q-1}$ appear in
\cite[Lemmas~1, 4 and~5]{Bie}, with $Q$ and $q^i$ in the place of $q$ and
$q'$ (Section~\ref{sec:zkw}). There \cite[Lemma~5]{Bie} gives
Lemma~\ref{lem:g0} for non-exceptional pairs and shows that $q^2+q+1$
divides $g_0$ for exceptional ones.

\begin{corollary}\label{cor:deg}
$W_d(1)=Q^2(\nu-1)$. For $a\ne 1$ with $\Nm(a)=1$ we have
$W_d(a)\in\{0,Q^2\}$, and $W_d(a)=Q^2$ for exactly $Q+1-\nu$ such $a$. These
are the elements $a=v^h\ne 1$ with $v\in\cV(F,\tau)$ and
$h\equiv q^i(Q^j-q^i)\kappa_2^{-1}\pmod\theta$; in particular they lie in
$G_0$.
\end{corollary}

\begin{proof}
By Proposition~\ref{prop:niho} and Lemma~\ref{lem:normalform},
$W_d(a)=Q(M_g-Q-1)$ for the class $[g]$ attached to $a$. The first two
statements follow from Propositions~\ref{prop:Mg} and~\ref{prop:param} and
Lemma~\ref{lem:nv}. The map $\iota\colon[y]\mapsto y^{Q-1}$ is an isomorphism from
$\PF$ onto $\ker\Nm$. Since $|\ker\Nm|=\theta$, we take the exponents
of elements of $\ker\Nm$ modulo $\theta$. In Lemma~\ref{lem:normalform} we have
$[g]=[y_0]^{\kappa_2}$ and $a=\sigma(\tau(y_0)/y_0)=\iota([y_0])^{q^ie_j}$,
where $e_j=(Q^j-1)/(Q-1)$. If $[g]=\rho([t])=[t]^{Q^j-q^i}$, then
$[y_0]=[t]^{(Q^j-q^i)\kappa_2^{-1}}$, and with $v=\tau(t)/t=\iota([t])^{e_j}$
we get $a=v^h$. By Lemma~\ref{lem:cubicH90}, $v$ runs through $\cV(F,\tau)$
as $[t]$ runs through $\PT$; by Proposition~\ref{prop:param}(b) and the
proof of Lemma~\ref{lem:nv}, $v^h=1$ exactly for the $\nu$ elements $v$ with
$\tau(v)=\sigma(v)$, and $v\mapsto v^h$ is injective on the others. Finally
$a=(v^{q^i\kappa_2^{-1}})^{Q^j-q^i}$
lies in $G_0$.
\end{proof}

If $\nu=2$, then also $W_d(1)=Q^2$, so that $W_d$ takes the value $Q^2$ on $Q$ elements of norm $1$. This completes the analysis of the norm-one case needed for Theorem~\ref{thm:main}.

For the applications in Section~\ref{sec:known}, we also determine the dimension $k(a)$ of the radical $\Rad_a$ for $a\in\ker\Nm$.

\begin{proposition}\label{prop:raddeg}
Let $a\in F$ with $\Nm(a)=1$.
\begin{enumerate}[label=\textup{(\alph*)}]
\item For $a\ne1$,
\[
k(a)=
\begin{cases}
r & \text{if } W_d(a)=Q^2,\\
0 & \text{if } W_d(a)=0 \text{ and } p\ne2,\\
1 & \text{if } W_d(a)=0 \text{ and } p=2.
\end{cases}
\]
\item For $a=1$,
\[
k(1)=
\begin{cases}
r+2 & \text{if } (i,j) \text{ is exceptional},\\
r+1 & \text{if } (i,j) \text{ is non-exceptional and } p=3,\\
r   & \text{otherwise}.
\end{cases}
\]
\end{enumerate}
\end{proposition}

\begin{proof}
(a) Let $y_0$ and $g$ be as in Lemma~\ref{lem:normalform}; then $g\notin K$,
as $a\ne 1$. As in the proof of that lemma,
$H_a(y_0u,y_0u')=\Lambda(u,u')$ with
$\Lambda(u,u')=\T\bigl(g\,u\,\sigma(\tau(u')-u')\bigr)$.
So, by Lemma~\ref{lem:rad}, $y_0u\in\Rad_a$ if and only if
$\Lambda(u,u')+\sigma(\Lambda(u',u))=0$ for all $u'\in F$. Now
$\Lambda(u,u')=0$ for all $u$ if and only if $u'\in K$, and
$\Lambda(u,u')=0$ for all $u'$ if and only if $gu\in T_0^\perp=K$, as
$\sigma(\tau(u')-u')$ runs through $T_0$. Choose a
$K$-basis $1,w_0,g^{-1}$ of $F$ and write $X=x+yw_0+zg^{-1}$,
$X'=x'+y'w_0+z'g^{-1}$. Then
\[
\Lambda(X,X')=x\bigl(A\sigma(y')+B\sigma(z')\bigr)
+y\bigl(C\sigma(y')+D\sigma(z')\bigr)
\]
with $A,B,C,D\in K$ and $AD-BC\ne 0$, since both radicals of $\Lambda$ are
lines.
Comparing the coefficients of $\sigma(x')$, $\sigma(y')$ and $\sigma(z')$, we
see that $y_0X\in\Rad_a$ if and only if
\[
\sigma(A)\sigma^2(y)+\sigma(B)\sigma^2(z)=0,\quad
Ax+Cy+\sigma(C)\sigma^2(y)+\sigma(D)\sigma^2(z)=0,\quad
Bx+Dy=0 .
\]
If $B=0$, then $A,D\ne 0$. The $Q+1$ points with $y=0$ and, for $y=1$, one
point for each $z\in K$ give $M_g=2Q+1$, and the conditions become $y=0$
and $Ax=-\sigma(D)\sigma^2(z)$, so $k(a)=r$. If $B\ne 0$, put
$\tilde x=x+(D/B)y$ and $\tilde z=z+\sigma^{-1}(A/B)y$, and define
$\tilde x'$, $\tilde z'$ in the same way. Then
$\Lambda(X,X')=B\tilde x\,\sigma(\tilde z')+Ey\,\sigma(y')$ with
$E=C-AD/B\ne 0$. So $\Lambda(X,X)=B\tilde x\,\sigma(\tilde z)+Ey\,\sigma(y)$,
$M_g=Q+1$, and in the coordinates $\tilde x,y,\tilde z$ the conditions
become $\tilde x=\tilde z=0$ and $Ey+\sigma(E)\sigma^2(y)=0$. As $\sigma^2|_K$
generates $\Gal(K/\F_q)$, by Hilbert's Theorem~90 the last equation has a
non-zero solution if and only if $\Nm_{K/\F_q}(-E/\sigma(E))=1$, and then
its solutions form an $\F_q$-space of dimension $1$. Here
$\Nm_{K/\F_q}(-E/\sigma(E))=(-1)^r=-1$. Hence $k(a)=0$ for $p$ odd and
$k(a)=1$ for $p=2$. Thus $B=0$ if and only if $M_g=2Q+1$, that is, by
$W_d(a)=Q(M_g-Q-1)$, if and only if $W_d(a)=Q^2$.

(b) For $a=1$ we have
$L_1(y)=\bigl(\sigma^2-\tau^{-1}\bigr)\bigl(\tau(y)-y\bigr)$ in
Lemma~\ref{lem:rad}. As $y\mapsto\tau(y)-y$ maps $F$ onto $T_0$ with kernel
$K$, we get $k(1)=r+\dim_{\F_q}(T_0\cap\F_{q^c})$, where $\F_{q^c}$ with
$c=\gcd(2i+rj,3r)$ is the fixed field of $\sigma^2\tau\colon x\mapsto
x^{q^{2i+rj}}$. As $\gcd(2i+rj,r)=1$, we have $c=\gcd(2i+rj,3)$, and $c=3$
if and only if $(i,j)$ is exceptional. If $c=1$, then
$T_0\cap\F_q=\{x\in\F_q:3x=0\}$, which is $\F_q$ for $p=3$ and $0$
otherwise. If $c=3$, then $3\nmid r$, $\F_{q^3}\cap K=\F_q$, and the
restriction of $\T$ to $\F_{q^3}$ is the trace of $\F_{q^3}/\F_q$, whose
kernel has dimension $2$.
\end{proof}

It follows from Lemmas~\ref{lem:WS}(c) and~\ref{lem:gauss} that
$|W_d(a)|=q^{(3r+k(a))/2}$ for every $a\in F^*$ with $W_d(a)\ne 0$.

\section{Proof of Theorem~\ref{thm:main} and its corollaries}
\label{sec:proofmain}

\begin{proof}[Proof of Theorem~\ref{thm:main}]
The statements on $d$ are Lemma~\ref{lem:arith}(c), and $W_d(a)\in\Z$ is
Proposition~\ref{prop:niho}. By Proposition~\ref{prop:nondeg} and
Corollary~\ref{cor:deg}, $W_d(a)\in\{0,\pm R\}$ if $\Nm(a)\ne 1$,
$W_d(a)\in\{0,Q^2\}$ if $\Nm(a)=1$ and $a\ne 1$, $W_d(1)=Q^2(\nu-1)$, and
$W_d(a)=Q^2$ for exactly $Q+1-\nu$ elements $a\ne 1$ of norm $1$. As
$R/Q^2=q^{(1-r)/2}$ is not an integer, neither $R$ nor $-R$
can equal $Q^2$ or $W_d(1)$. This proves (i), (ii) and the last
assertion. Put
\[
N_\pm=\#\{a\in F^*:W_d(a)=\pm R\}.
\]

Since $x\mapsto x^d$ permutes $F$, we have $W_d(0)=0$, and by orthogonality
of characters
\[
\sum_{a\in F}W_d(a)=Q^3,\qquad \sum_{a\in F}W_d(a)^2=Q^6 ,
\]
the $W_d(a)$ being real. Hence
\begin{align*}
Q^2(\nu-1)+Q^2(Q+1-\nu)+R\,(N_+-N_-)&=Q^3,\\
Q^4(\nu-1)^2+Q^4(Q+1-\nu)+R^2\,(N_++N_-)&=Q^6 .
\end{align*}
The first equation gives $N_+=N_-$. With $R^2=qQ^3$ and
$(\nu-1)^2+1-\nu=(\nu-1)(\nu-2)$ the second gives
\[
N_++N_-=\frac{Q}{q}\Bigl(Q^2-Q-(\nu-1)(\nu-2)\Bigr),
\]
which is (iii); (iv) follows.
\end{proof}

All multiplicities are positive: $Q+1-\nu\ge Q-q>0$,
$Q^2-Q-(\nu-1)(\nu-2)\ge Q^2-Q-q(q-1)>0$, and by Corollary~\ref{cor:deg}
there are $Q^2+\nu-1>0$ elements $a\ne 1$ of norm $1$ with $W_d(a)=0$.

\begin{proof}[Proof of Corollaries~\ref{cor:four} and~\ref{cor:five}]
The shift $h=0$ corresponds to $a=1$. If $\nu\in\{1,2\}$ then
$(\nu-1)(\nu-2)=0$, so $N_\pm=\frac12q^{r-1}(Q^2-Q)$, and the value $Q^2$
is taken $Q$ times: for $\nu=2$ this includes $a=1$, for $\nu=1$ we have
$W_d(1)=0$. The number of zeros is $Q^3-1-Q-2N_\pm$. This is
Corollary~\ref{cor:four}.
If $\nu=0$ then $W_d(1)=-Q^2$, the value $Q^2$ is taken $Q+1$ times,
$N_\pm=\frac12q^{r-1}(Q^2-Q-2)$, and the number of zeros is
$Q^3-1-1-(Q+1)-2N_\pm$. If $\nu=q+1$ then $W_d(1)=qQ^2$, the value $Q^2$ is
taken $Q-q$ times, $N_\pm=\frac12q^{r-1}(Q^2-Q-q^2+q)$, and the number of
zeros is $Q^3-1-1-(Q-q)-2N_\pm$. This is Corollary~\ref{cor:five}.
\end{proof}

\section{Equivalence classes}\label{sec:classes}

Every residue modulo $N=p^n-1$ can be written as $\sum_{u\in\Z/n}c_up^u$
with digits $0\le c_u\le p-1$, and for a non-zero residue this expansion is
unique. We call it the \emph{reduced expansion}. Multiplication by $p$
shifts the digits cyclically. For $p=2$, a sum of $m<n$ powers of $2$ has at
most $m$ non-zero digits: adding $2^u$ to a residue either sets the digit at
$u$ or, by carries, clears a run of ones and sets one digit.

\begin{lemma}\label{lem:digits}
Let $a,b,a',b'$ be non-zero residues modulo $3r$ and suppose that
\begin{equation}\label{eq:pi}
(q^a+1)(q^b+1)\equiv p^s\,(q^{a'}+1)(q^{b'}+1)\pmod N
\end{equation}
for some integer $s$. Then one of the following holds:
\begin{enumerate}[label=\textup{(\arabic*)}]
\item $a'\equiv\pm a$ and $b'\equiv\pm b$, or $a'\equiv\pm b$ and
$b'\equiv\pm a$ \textup{(}mod $3r$, with independent signs\textup{)};
\item $a\equiv\pm b$ and $a'\equiv\pm b'\pmod{3r}$.
\end{enumerate}
\end{lemma}

\begin{proof}
The left side is $q^{a+b}+q^a+q^b+1$, a sum of four powers of $p$ with
exponents $e\cdot\{a+b,a,b,0\}$ modulo $n=3re$. As $a,b\ne 0$ and $3r$ is
odd, two of the four exponents coincide only if $a=b$ or $a=-b$, and then
the other two are different from them and from each other. If
$a\not\equiv\pm b$, the reduced expansion has exactly four digits $1$
($n\ge 9$). If $a\equiv\pm b$, the residue is $2p^x+p^y+p^z$ with distinct
$x,y,z$; for $p$ odd its reduced expansion has the digits $2,1,1$, and for
$p=2$ it has at most three digits $1$. The same holds for the right side,
and the factor $p^s$ only shifts the digits. So either (2) holds, or
$a\not\equiv\pm b$, $a'\not\equiv\pm b'$ and the two sets of exponents
agree. In the latter case $e\mid s$, and with $s=es'$ we get, in $\Z/3r$,
\[
\{0,a,b,a+b\}=s'+\{0,a',b',a'+b'\}.
\]
Summing the four elements on each side gives $a+b=2s'+a'+b'$.
Translation by $s'$ therefore intertwines the involutions
$x\mapsto a'+b'-x$ and $x\mapsto a+b-x$.
Since $a\not\equiv\pm b$, the latter has no fixed point on the
left-hand set. Thus translation by $s'$ sends the pairs
$\{0,a'+b'\}$ and $\{a',b'\}$ to $\{0,a+b\}$ and $\{a,b\}$
in either order. In the first case $s'\in\{0,a+b\}$ and
$\{a',b'\}$ is $\{a,b\}$ or $\{-a,-b\}$. In the second case $s'\in\{a,b\}$
and $\{a',b'\}$ is $\{-a,b\}$ or $\{a,-b\}$. This is (1).
\end{proof}

For $\gcd(i,3r)=1$ and $l\equiv i\pmod r$, $l\not\equiv i\pmod{3r}$, let
$D(i,l)$ be the normalised solution of $D\,(q^i+1)\equiv q^l+1\pmod N$. So
$d_{i,j}=D(i,i+rj)$, and every such pair $(i,l)$ modulo $3r$ arises from
exactly one $(i,j)$. Note that $l\not\equiv 0$ and
$l\not\equiv -i\pmod{3r}$, because $l\equiv i\pmod r$ is a unit modulo $r$
and $r\ge 3$.

\begin{proposition}\label{prop:equiv}
\begin{enumerate}[label=\textup{(\alph*)}]
\item $D(-i,-l)\equiv q^{\,i-l}D(i,l)\pmod N$.
\item If $3\nmid l$, then $D(l,i)$ is defined and
$D(i,l)\,D(l,i)\equiv 1\pmod N$.
\item If $D(i,l)$ and $D(i',l')$ are equivalent, then $(i',l')$ is one of
$\pm(i,l)$, $\pm(l,i)$ modulo $3r$.
\end{enumerate}
\end{proposition}

\begin{proof}
(a) $x=q^{\,i-l}D(i,l)$ satisfies
$x\,(q^{-i}+1)=q^{-l}D(i,l)(q^i+1)\equiv q^{-l}+1$ and
$x\equiv 1\pmod{q-1}$; use the uniqueness in Lemma~\ref{lem:arith}(c).

(b) If $3\nmid l$ then $\gcd(l,3r)=1$. Put $x=D(i,l)D(l,i)$. Then
$(x-1)(q^i+1)(q^l+1)\equiv 0\pmod N$ and $x\equiv 1\pmod{q-1}$. By
Lemma~\ref{lem:arith}(a), $(q^i+1)(q^l+1)$ is coprime to the odd part of
$N$, and $v_2(N)=v_2(q-1)$. Hence $x\equiv 1\pmod N$.

(c) Let $D(i,l)\equiv p^sD(i',l')$ or $D(i,l)D(i',l')\equiv p^s$.
Multiplying by $(q^i+1)(q^{i'}+1)$ we obtain \eqref{eq:pi} with
\[
(a,b;a',b')=(l,i';l',i)\qquad\text{or}\qquad(a,b;a',b')=(l,l';i,i').
\]
We use repeatedly: if $x\equiv\pm x'\pmod{3r}$ and
$y\equiv\pm y'\pmod{3r}$, where $x\equiv y$ and $x'\equiv y'\pmod r$ are
units modulo $r$, then the two signs are equal, because $r\ge 3$. Recall
also that $l\not\equiv\pm i\pmod{3r}$.

First congruence. In case (1) of Lemma~\ref{lem:digits}, either
$l'\equiv\pm l$ and $i\equiv\pm i'$, so $(i',l')=\pm(i,l)$; or
$l'\equiv\pm i'$ and $i\equiv\pm l$, which is impossible. In case (2),
$l\equiv\pm i'$ and $l'\equiv\pm i$, so $(i',l')=\pm(l,i)$.

Second congruence. In case (1), either $i\equiv\pm l$, impossible; or
$i\equiv\pm l'$ and $i'\equiv\pm l$, so $(i',l')=\pm(l,i)$. In case (2),
$l\equiv\pm l'$ and $i\equiv\pm i'$, so $(i',l')=\pm(i,l)$.
\end{proof}

\begin{proof}[Proof of Theorem~\ref{thm:classes}]
With $l=i+rj$ the pairs $-(i,l)$, $(l,i)$, $-(l,i)$ correspond to
$(-i,-j)$, $(i+rj,-j)$, $(-i-rj,j)$. So (a) follows from
Proposition~\ref{prop:equiv}: parts (a) and (b) give these equivalences,
the last two when $3\nmid l$, so that $D(l,i)$ is defined; and part (c)
gives the converse, because then $i'=\pm l$ is prime to $3r$. The four
pairs $\pm(i,l)$, $\pm(l,i)$ are
distinct. If $(i,j)$ is exceptional, then $l\equiv 2i\pmod 3$ is prime to
$3$, and $(-i,-j)$ and $(l,-j)$ are exceptional too; so the exceptional
pairs form classes of four. If $(i,j)$ is not exceptional and $3\nmid r$,
then $rj\equiv -i\pmod 3$, so $3\mid l$ and the class is $\{\pm(i,j)\}$. If
$3\mid r$, no pair is exceptional, $l\equiv i\pmod 3$, and all classes have
four elements. There are $2\varphi(3r)$ pairs $(i,j)$, half of them
exceptional if $3\nmid r$, and then $4\mid\varphi(3r)=2\varphi(r)$. This
gives (b).
\end{proof}

Distinct pairs may give the same decimation, for instance
$d_{4,1}=d_{7,2}$ for $(q,r)=(2,3)$; by Theorem~\ref{thm:classes}(a) the
classes of decimations correspond to the classes of pairs, so the counts in
(b) are counts of classes of decimations.

\section{Relation to known families}\label{sec:known}

\subsection{The known four-valued families}

\begin{proposition}\label{prop:ineq}
Let $d=d_{i,j}$.
\begin{enumerate}[label=\textup{(\alph*)}]
\item If $n$ is even, $d$ is not equivalent to any exponent of Niho type,
that is, to any $d'$ with $\gcd(d',N)=1$ and
$d'\equiv 1\pmod{p^{n/2}-1}$, nor to any decimation of the family
\textup{(N)}.
\item If $p$ is odd and $n$ is even, $d$ is not equivalent to $2p^{n/2}-1$.
\item If $p=3$, $d$ is not equivalent to $3^k+2$ or $3^{2k}+2$, where
$k=n/3$.
\end{enumerate}
\end{proposition}

\begin{proof}
(a) Equivalent decimations have the same distribution of $W$
\cite[Lemma~2]{HL}. By Niho's theorem \cite[Lemma~4]{HL}, which holds for
every prime $p$, $W_{d'}(a)$ is $p^{n/2}$ times an
integer $\ge -1$ for $d'$ of Niho type, and by \cite[Theorem~4]{HL} the
decimations of (N) have $W\ge -2^{n/2}$ as well. But $W_d$ takes the value
$-R=-p^{(n+e)/2}<-p^{n/2}$ by Theorem~\ref{thm:main}(iii).

(b) $2p^{n/2}-1$ is of Niho type.

(c) Here $q^i\equiv 3^m$ with $m\equiv ei\pmod n$, and $k=re$ does not
divide $m$ because $r\nmid i$. Further $q^iQ^j\equiv 3^{m+jk}$. Suppose $d$
is equivalent to $d'=3^{zk}+2$, $z\in\{1,2\}$: $d\equiv 3^sd'$ or
$dd'\equiv 3^s$. Multiplying by $\kappa_1\equiv 3^m+1$ we get
\[
3^{m+jk}+1\equiv 3^{s+zk+m}+3^{s+zk}+2\cdot 3^{s+m}+2\cdot 3^s
\]
or
\[
3^{m+(j+z)k}+3^{zk}+2\cdot 3^{m+jk}+2\equiv 3^{s+m}+3^s .
\]
In each sum the exponents are pairwise incongruent modulo $n$: two of them
differ by $\pm m$ or $\pm zk$, which are not divisible by $n$, or by
$\pm m$ plus a multiple of $k$, which is not divisible by $k$. So these are reduced
expansions (Section~\ref{sec:classes}) with digit sums $2$ and $6$, a
contradiction.
\end{proof}

\begin{proof}[Proof of Corollary~\ref{cor:op5}]
For $q\not\equiv 2\pmod 3$ the four-valued $d_{i,j}$ are those with
$rj\not\equiv i\pmod 3$ (Corollaries~\ref{cor:four} and~\ref{cor:five}).
They form $\varphi(3r)/2$ classes by Theorem~\ref{thm:classes}(b), and they
are inequivalent to the decimations of (N), (H), (Z) by
Proposition~\ref{prop:ineq}.
\end{proof}

Decimations $d_{i,j}$ for different pairs $(q,r)$ with the same field are
inequivalent, since the smallest non-zero value of $|W_d|$ is
$q^{(3r+1)/2}=p^{(n+e)/2}$. For instance, over $\F_{3^{45}}$ the pairs
$(q,r)=(3,15)$, $(27,5)$, $(243,3)$ give $12+4+3=19$ classes of four-valued
decimations; with the two classes of (Z) there are at least $21$.

\begin{proof}[Proof of Corollary~\ref{cor:count}]
The pairs $(q,r)$ with $r\ge 3$ odd and $q^{3r}=p^{6m}$ are the pairs
$(p^{2m/r},r)$ with $r>1$ a divisor of $m$. Here $2m/r$ is even, so
$q\not\equiv 2\pmod 3$, and by Corollary~\ref{cor:op5} each pair gives
exactly $\varphi(3r)/2$ classes, none of which contains a decimation of (N),
(H), (Z); classes for different $r$ are distinct, as just noted. If
$r=3^\alpha r'$ with $r'\mid m'$, then
$\varphi(3r)/2=3^\alpha\varphi(r')$, so
$\sum_{r\mid m}\varphi(3r)/2=\frac{3^{\beta+1}-1}{2}\,m'=\frac{3m-m'}{2}$.
Removing the term $r=1$, which is $1$, gives $\mathcal N(m)$, and $m'\le m$
gives $\mathcal N(m)\ge m-1$.
\end{proof}

For $q=3$ the distribution of Corollary~\ref{cor:four} is that of the
family (Z) \cite[Theorem~5(2)]{HL}, although the decimations are
inequivalent to those of (Z). The exponents $d_Z\in\{3^k+2,3^{2k}+2\}$ of (Z)
satisfy $d_Z\equiv 3\pmod{Q-1}$, where $Q=3^k$, so
$3^{k-1}d_Z\equiv 1\pmod{Q-1}$. As $3^{k-1}d_Z$ has the same Weil sums as
$d_Z$, the first step of the proof of Proposition~\ref{prop:niho} gives
$W_{d_Z}(a)=Q\,(M_Z(a)-Q-1)$, where $M_Z(a)$ is the number of $[u]\in\PF$
with $\T(u^{3^{k-1}d_Z}-au)=0$. By \cite[Theorem~5(2)]{HL} and Corollary~\ref{cor:four}, both spectra
have values $0,\pm R,Q^2$, with $Q^2$ occurring $Q$ times.
The total count $Q^3-1$ and the first two power moments determine
the other three frequencies uniquely.

For example, a computer search shows that
over $\F_{3^9}$ there are exactly five equivalence classes of four-valued
decimations: the classes of $3^3+2$ and $3^6+2$, and the three classes of
the $d_{i,j}$ (represented by $61$, $547$, $1049$); all five have the same
distribution. The seven exponents reported in \cite[(21) and Table~2]{SM23}
have the following least representatives.
\begin{center}
\begin{tabular}{lrrrrrrr}
\toprule
Exponent & $547$ & $679$ & $835$ & $1049$ & $1979$ & $2627$ & $3227$\\
Least representative & $547$ & $29$ & $55$ & $1049$ & $547$ & $1049$ & $61$\\
\bottomrule
\end{tabular}
\end{center}
Starodubtsev and Myshko report the correlation values but omit
their frequencies.

Over $\F_{2^{18}}$ there are exactly three classes of four-valued decimations,
those of the $d_{i,j}$ with $(q,r)=(4,3)$, represented by $205$, $3277$,
$5371$, in agreement with Corollary~\ref{cor:count} for $p=2$ and $m=3$;
here $n\equiv 2\pmod 4$ and the family (N) is empty. Langevin
computed the spectra of all power permutations of $\F_{2^n}$ with
$n\le 25$ \cite{Lan07}; see also \cite{AL13}.

\subsection{The case \texorpdfstring{$r=3$}{r = 3}: Kasami type}

\begin{proposition}\label{prop:r3}
Let $r=3$, so $N=q^9-1$. If $j\equiv -i\pmod 3$, then $D=q^{2i}d_{i,j}$
satisfies $D\,(q^i+1)\equiv q^{2i}+1\pmod N$. If $j\equiv i\pmod 3$ and
$l=i+3j$, then $D=(q^{-2l}d_{i,j})^{-1}$ satisfies
$D\,(q^l+1)\equiv q^{2l}+1\pmod N$.
\end{proposition}

\begin{proof}
In the first case $i+3j\equiv -2i\pmod 9$, so
$\kappa_2\equiv q^{-2i}(q^{2i}+1)$. In the second case
$i\equiv -2l\pmod 9$, so $\kappa_1\equiv q^{-2l}(q^{2l}+1)$ and
$q^{-2l}d_{i,j}\,(q^{2l}+1)\equiv q^l+1$; here $3\nmid l$. In both cases
$D\equiv 1\pmod{q-1}$.
\end{proof}

So for $r=3$ the $d_{i,j}$ are, up to equivalence, the Kasami-type
decimations $(q^{2t}+1)/(q^t+1)$ over $\F_{q^9}$, $\gcd(t,9)=1$; in base $p$
these are the decimations $(p^{2c}+1)/(p^c+1)$ with $n/\gcd(n,c)=9$. We
call them of Kasami type because for $p=2$ their values follow from
Kasami's theorem \cite{Kas71}; they are not the Kasami exponents
$2^{2c}-2^c+1$. For
$p$ odd, $\gcd(q^t+1,N)=2$ and $D(q^t+1)\equiv q^{2t}+1\pmod N$ has two
solutions; by $(q^{2t}+1)/(q^t+1)$ we mean the one with
$D\equiv 1\pmod{q-1}$, which is the one in Proposition~\ref{prop:r3}. The
following is known for $p=2$.
\begin{itemize}[leftmargin=2.2em]
\item If $n$ is odd, $C_d$ takes at most the five values $-1$,
$-1\pm 2^{(n+e')/2}$, $-1\pm 2^{(n+3e')/2}$, where $e'=\gcd(n,c)$
\cite[Theorem~8(i)]{HL}; this follows from Kasami's theorem \cite{Kas71}.
For $n=9e$ we have $e'=e$, and these are the values of
Corollary~\ref{cor:five}(a).
\item For $1\le c<n$ with $n/\gcd(n,c)$ odd and at least $5$, Luo
\cite[Lemma~3]{Luo} shows that the forms
$\Tr(\alpha x^{2^{2c}+1}+\beta x^{2^c+1})$ with $(\alpha,\beta)\ne(0,0)$
have a radical of dimension $1$
or $3$ over $\F_{2^{\gcd(n,c)}}$, and counts the forms of each kind
\cite[(12)]{Luo}. For $n/\gcd(n,c)=9$ his count says that
$q^6+q^4+q^2+1$ elements $a\in F^*$ have $k(a)=3$, among them the $Q+2-\nu$
elements of norm $1$ with $k(a)=r=3$ of Proposition~\ref{prop:raddeg}; we
find $85$ and $4369$ such $a$ for $q=2$ and $q=4$, as predicted. Luo
determines the distribution of these sums with an additional linear term,
and notes that the correlation distribution of the family of sequences
built from them could not be determined.
\item For $n$ odd, Johansen and Helleseth \cite{JH} determined the
distribution for $c=1$, that is, for $d=5/3$, by means of Kloosterman sums
and related exponential sums. Johansen, Helleseth and Kholosha \cite{JHK}
expressed the distribution for $\gcd(c,n)=1$ in terms of exponential sums
and proved that $d=17/5$ ($c=2$) has the same distribution as $5/3$; see
\cite[Section~5]{HL}. In our family this concerns the single case $q=2$,
$n=9$. There the three classes of the $d_{i,j}$ are those of $5/3$, $17/5$
and $257/17$, and the last is equivalent to $11$, since
$11\cdot 257/17\equiv 2^4\pmod{511}$.
\item For $n$ odd, Boston and McGuire \cite{BM10} determined the weight
distributions of the duals of the cyclic codes with zeros $\xi^3,\xi^5$
and $\xi,\xi^{11}$, hence the distributions for $d=5/3$ and $d=11$,
and proved that these agree \cite[Theorem~6]{BM10}; the case $n=9$ is
tabulated in \cite[Sections~4.3 and~5.3]{BM10}.
\end{itemize}
For $r=3$, Theorem~\ref{thm:main} gives the complete distribution
for every $q$. In this case $C_d$ is four-valued precisely when
$q\not\equiv2\pmod 3$. If $q\equiv2\pmod 3$, the value $-1-q^6$
occurs only at $h=0$.

\subsection{The case \texorpdfstring{$r\ge 5$}{r >= 5}}

\begin{proposition}\label{prop:kasami}
Let $p=2$, $r\ge 5$ and $1\le t\le n-1$; in \textup{(b)}, and in
\textup{(a)} with $c_2=1$, let $t\notin\{n/3,2n/3\}$. Then
$d_{i,j}$ is not equivalent to
\begin{enumerate}[label=\textup{(\alph*)}]
\item a decimation $(2^{c_1t}+1)/(2^{c_2t}+1)$ with
$(c_1,c_2)\in\{(2,1),(5,1),(5,3)\}$, if $n$ is odd \cite[Theorem~8]{HL},
\cite{YG06,JH} (no condition on $\gcd(n,t)$ is imposed in
\cite[Theorem~8]{HL});
\item a decimation $(2^{2t}+1)/(2^t+1)$ with $n/\gcd(n,t)$ odd.
\end{enumerate}
\end{proposition}

\begin{proof}
Let $e'=\gcd(n,t)$. In (b), and in (a) with $c_2=1$, the hypothesis on
$t$ excludes $e'=n/3$, for which $(n+3e')/2=n$ and these decimations are
powers of $2$ modulo $N$. In all other cases all non-zero values of
the Weil sums of
the decimation have absolute value $2^{(n+e')/2}$ or $2^{(n+3e')/2}$: for
(a) by \cite[Theorem~8]{HL}, for (b) by \cite[Lemmas~1 and~3]{Luo}, since
the substitution $x=y^{2^t+1}$, a bijection of $F$ as
$\gcd(2^t+1,N)=1$, turns these Weil sums into the sums of the quadratic
forms $\Tr(y^{2^{2t}+1}+ay^{2^t+1})$. By
Theorem~\ref{thm:main}, $|W_d|$ takes the values $2^{(n+e)/2}$ and
$q^{2r}=2^{2n/3}$, and $(n+e)/2<2n/3$. An equivalence would force
$\{(n+e)/2,\,2n/3\}\subseteq\{(n+e')/2,\,(n+3e')/2\}$, hence
$(n+e)/2=(n+e')/2$ and $2n/3=(n+3e')/2$, that is, $n=9e$ and $r=3$.
\end{proof}

\subsection{Five-valued families}
The survey lists the known five-valued families in
\cite[Theorems~6--8 and 10--13]{HL}. The decimations of Theorems 6, 10, 11
and 12 there are of Niho type, so by Proposition~\ref{prop:ineq}(a) they
are not equivalent to any $d_{i,j}$. Those of Theorem~7 ($p=2$) have
$|W|\in\{0,2^{n/2},2^{n/2+1}\}$, and those of Theorem~13 ($p$ odd) have the
values $0$, $\pm p^{n/2}$ and $(p^n\pm p^{n/2})/2$; neither fits
Theorem~\ref{thm:main}, where
$|W_d|$ takes both values $p^{(n+e)/2}$ and $p^{2n/3}$, and also
$p^{2n/3+e}$ for exceptional pairs. Theorem~8 is
covered by Proposition~\ref{prop:kasami}(a) for $r\ge 5$; for the values
$t\in\{n/3,2n/3\}$ excluded there, Theorem~8 gives no non-zero Weil sum of
absolute value less than $2^{2n/3}$, whereas $2^{(n+e)/2}<2^{2n/3}$ occurs in
our family. For $r=3$, $p=2$
and $n$ odd, the $d_{i,j}$ are equivalent to the decimations of
\cite[Theorem~8(i)]{HL} with $n=9\gcd(n,t)$. For such $n$ and $t$, the
decimation $(2^{5t}+1)/(2^t+1)$ of \cite[Theorem~8(ii)]{HL} is the inverse
of the decimation $(2^{10t}+1)/(2^{5t}+1)$ of \cite[Theorem~8(i)]{HL},
because $10t\equiv t\pmod n$ and $\gcd(n,5t)=\gcd(n,t)$. So the five-valued
decimations of Corollary~\ref{cor:five} with $r\ge 5$, or with $p$ odd, are
not in these lists either.

\subsection{The APN binomials of Budaghyan, Carlet and Leander}

Let $q=2$, $3\nmid r$ and let $(i,j)$ be exceptional. Budaghyan, Carlet,
Felke and Leander \cite{BCFL} and Budaghyan, Carlet and Leander \cite{BCL}
showed that the binomials
\[
f(x)=x^{2^i+1}+c\,x^{Q^j+2^iQ^{-j}}
\]
are almost perfect nonlinear on $F=\F_{2^{3r}}$, where $c$ is a generator
of the group $\ker\Nm$. We use the form of the statement given in
\cite{BBMM}: there $n=3k$ with $k=r$ and $s=i$, and the condition on the
exponents is $rj\equiv i\pmod 3$. Bracken, Byrne, Markin and McGuire
\cite{BBMM} determined the Fourier spectrum of $f$: for $n$ odd it is
$\{0,\pm 2^{(n+1)/2}\}$. The two exponents of $f$ are, up to
Frobenius, our $\kappa_1$ and $\kappa_2$; the precise relation is as
follows.

\begin{proposition}\label{prop:bcl}
Let $q=2$, $3\nmid r$, $(i,j)$ exceptional and $d=d_{i,j}$; then $g_0=7$ by
Lemma~\ref{lem:g0}, so $G_0$ is the subgroup of index $7$ of $\ker\Nm$. For
every $b\in F^*$ there is
$a\in\ker\Nm\setminus G_0$ such that the quadratic form $\Tr(b f(x))$ is
equivalent to $\Tr(x^{\kappa_2}+a\,x^{\kappa_1})$, and
$\sum_{x\in F}(-1)^{\Tr(bf(x))}=W_d(a)$. Every $a\in\ker\Nm\setminus G_0$
arises in this way for suitable $b$ and $c$.
\end{proposition}

\begin{proof}
Since $\kappa_2Q^j\equiv Q^j+2^iQ^{-j}\pmod N$, we have
$\Tr(bf(x))=\Tr(bx^{\kappa_1}+\beta x^{\kappa_2})$ with
$\beta=(bc)^{Q^{-j}}$. Choose $z$ with $z^{\kappa_2}=\beta^{-1}$ and
substitute $x\mapsto zx$: the form becomes
$\Tr(x^{\kappa_2}+a\,x^{\kappa_1})$ with $a=bz^{\kappa_1}$, and the
substitution $y=x^{\kappa_1}$ gives the sum $W_d(a)$. Now
\[
a^{\kappa_2}=b^{\,\kappa_2-Q^{-j}\kappa_1}\,c^{-Q^{-j}\kappa_1},\qquad
\kappa_2-Q^{-j}\kappa_1\equiv(1-Q^j)(2^iQ^j+Q^j+1)\pmod N .
\]
So $\Nm(a)^{\kappa_2}=1$, hence $\Nm(a)=1$, because
$\gcd(\kappa_2,Q-1)=1$. The elements $b^{1-Q^j}=b/\tau(b)$ run through
$\ker\Nm$, and
$2^iQ^j+Q^j+1\equiv Q^j(2^i-Q^j)\pmod\theta$. As $3\mid rj-i$ and
$\gcd(rj-i,r)=1$, we get $\gcd(2^i-2^{rj},N)=2^3-1=7$, and $7\mid\theta$.
So $a^{\kappa_2}$ runs through the coset $c^{-Q^{-j}\kappa_1}G_0$. As
$\kappa_1$ and $\kappa_2$ are prime to $\theta$, $a$ runs through a coset
$c'G_0$ with $c'$ a generator of $\ker\Nm$, and every coset other than
$G_0$ occurs for a suitable $c$.
\end{proof}

By \cite{BBMM}, for $b\ne 0$ the forms $\Tr(bf(x))$ have a radical of
dimension $1$, so
$k(a)=1$ for $a\in\ker\Nm\setminus G_0$, in agreement with
Proposition~\ref{prop:raddeg}. In fact $W_d(a)=0$ for all these $a$: by
Corollary~\ref{cor:deg}, the $Q-1$ elements $a$ of norm $1$ with
$W_d(a)\ne 0$, namely $a=1$ with $W_d(1)=2Q^2$ and the $Q-2$ elements with
$W_d(a)=Q^2$, all lie in $G_0$. The quadratic forms studied in
\cite{BCL,BBMM} thus correspond to a part of the degenerate forms $H_a$ of
the exceptional case, with all linear terms added, while
Theorem~\ref{thm:main} concerns all $a\in F$ without linear terms.

\subsection{The planar binomials of Zha, Kyureghyan and Wang and of
Bierbrauer}\label{sec:zkw}

Let $p$ be odd and, for $c\in F^*$,
\[
f_c(x)=x^{q^i+1}-c\,x^{Q^j+q^iQ^{-j}} .
\]
Let $c$ be a generator of $\ker\Nm$. Zha, Kyureghyan and Wang \cite{ZKW}
showed that $f_c$ is planar if $(i,j)$ is exceptional and $3\nmid e$.
Bierbrauer \cite[Theorem~4]{Bie} showed that $f_c$ is planar if $(i,j)$ is
exceptional, without the condition $3\nmid e$, and also if
$q\equiv 1\pmod 3$.
In the notation of Zha, Kyureghyan and Wang \cite{ZKW}, we have
$k=er$, $n=3k$, $s=ei$ and $c=u^{p^k-1}=u^{Q-1}$ for a primitive
element $u$. Their Theorems~1 and~2 correspond to $j=1$ and $j=2$,
respectively. Their parity condition holds since $n/\gcd(s,n)=3r$.

Bierbrauer \cite{Bie} treats $j=2$. His parameters $q,q',s',t'$
correspond to $Q,q^i,r,i$, respectively.
The first condition in \cite[Theorem~4]{Bie},
$s'+t'\equiv0\pmod 3$, means that $(i,2)$ is exceptional.
His second condition, $q\equiv q'\equiv1\pmod 3$, becomes
$Q\equiv q^i\equiv1\pmod 3$ in our notation. This is equivalent
to $q\equiv1\pmod 3$. The substitution
$x\mapsto x^{q^{-i}}$ turns $f_c$ for the pair $(i,1)$ into $f_c$ for the
pair $(3r-i,2)$. For $q=2$ and $(i,j)$ exceptional the same formula gives
the APN binomials of \cite{BCFL,BCL}, and Proposition~\ref{prop:bcl} has the
following analogue.

\begin{proposition}\label{prop:zkw}
Let $p$ be odd and $c\in\ker\Nm$. For every $b\in F^*$ there
are $\lambda\in K^*$ and $a\in\ker\Nm$ such that the quadratic form
$\Tr(bf_c(x))$ on the $\F_p$-vector space $F$ is equivalent to
$\Tr_{K/\F_p}(\lambda H_a(x,x))$, and its radical has dimension $e\,k(a)$
over $\F_p$.
As $b$ runs through $F^*$, $a$ runs through a coset $c'G_0$, where
$c'=c^{\mu}$ for some integer $\mu$ prime to $\theta$; so $c'\in G_0$ if
and only if
$c\in G_0$, and $c'$ is a generator of $\ker\Nm$ if and only if $c$ is. In
particular, $f_c$ is planar if and only if $k(a)=0$ for all $a\in c'G_0$.
\end{proposition}

\begin{proof}
Since $Q^j\kappa_2\equiv Q^j+q^iQ^{-j}\pmod N$, we have
$\Tr(bf_c(x))=\Tr(bx^{\kappa_1}+\beta x^{\kappa_2})$ with
$\beta=(-bc)^{Q^{-j}}$. As $[F:K]=3$ is odd, a non-square of $K$ is a
non-square of $F$, so there is $\lambda\in K^*$ such that $\lambda/\beta$
is a square of $F$; as $\gcd(\kappa_2,N)=2$, there is $z\in F^*$ with
$\beta z^{\kappa_2}=\lambda$. The substitution $x\mapsto zx$ gives the form
$\Tr(\lambda x^{\kappa_2}+bz^{\kappa_1}x^{\kappa_1})
=\Tr_{K/\F_p}(\lambda H_a(x,x))$ with $a=-bz^{\kappa_1}/\lambda$. By the
proof of Lemma~\ref{lem:WS}(b),(c), this form is equivalent to
$\Tr_{\F_q/\F_p}(\Phi_1)$ or to $\Tr_{\F_q/\F_p}(\gamma\Phi_1)$, whose
radical is $\Rad_a$.

As $\kappa_1\equiv\kappa_2\pmod{Q-1}$, we have
$\Nm(z)^{\kappa_1}=\Nm(z)^{\kappa_2}=\lambda^3/\Nm(\beta)$, and
$\Nm(\beta)=\Nm(-bc)=-\Nm(b)$ because $\Nm(-1)=(-1)^\theta=-1$ and
$\Nm(c)=1$. Hence
$\Nm(a)=-\Nm(b)\Nm(z)^{\kappa_1}\lambda^{-3}=1$. As $\kappa_1$ and
$\kappa_2$ are even and $\lambda^{\kappa_1-\kappa_2}=1$,
\[
a^{\kappa_2}=b^{\kappa_2}\beta^{-\kappa_1}
=b^{\,\kappa_2-Q^{-j}\kappa_1}\,c^{-Q^{-j}\kappa_1};
\]
in particular $a$ is determined by $b$, as $a\in\ker\Nm$ and $\kappa_2$ is
prime to $\theta$. As in the proof of Proposition~\ref{prop:bcl},
$\kappa_2-Q^{-j}\kappa_1\equiv(1-Q^j)(q^iQ^j+Q^j+1)\pmod N$, the elements
$b^{1-Q^j}$ run through $\ker\Nm$, and
$q^iQ^j+Q^j+1\equiv Q^j(q^i-Q^j)\pmod\theta$. So $a^{\kappa_2}$ runs
through the coset $c^{-Q^{-j}\kappa_1}G_0$. Since $\kappa_1$, $\kappa_2$
and $Q$ are prime to $\theta$, $a$ runs through a coset $c'G_0$ with
$c'=c^{\mu}$ for some $\mu$ prime to $\theta$. As $\mu$ is prime to
$\theta$, and hence to $g_0$, we have $c'\in G_0$ if and only if
$c\in G_0$, and $c'$
generates $\ker\Nm$ if and only if $c$ does. Finally, $f_c$ is planar if
and only if the forms $\Tr(bf_c(x))$, $b\ne 0$, are all non-degenerate.
\end{proof}

The following criterion is proved by an adaptation of Bierbrauer's trace
method \cite{Bie}.

\begin{proposition}\label{prop:planar}
Let $p$ be odd and $c\in\ker\Nm$. Then $f_c$ is planar if and only if
$c\notin G_0$.
\end{proposition}

\begin{proof}
The substitution $x\mapsto x^{q^{-i}}$ replaces the pair $(i,1)$ by
$(3r-i,2)$ and does not change $G_0$, as
$q^i(Q^2-q^{3r-i})\equiv Q^2(q^i-Q)\pmod\theta$. So we may assume $j=2$.
Write $s=q^i$, so that $f_c(x)=x^{s+1}-c\,x^{Q^2+sQ}$, and
$D_0=(Q-1)(Q+s+1)$. For $a\in F^*$ and $x\in F$,
\[
\frac{f_c(a(x+1))-f_c(ax)-f_c(a)}{a^{s+1}}
=\Delta_u(x):=x+x^s-u\bigl(x^{Q^2}+x^{sQ}\bigr),\qquad u=ca^{D_0} .
\]
As $f_c$ is a Dembowski--Ostrom polynomial, it is planar if and only if
$\Delta_u$ has no root $x\ne 0$ for every $a\in F^*$. Since
$Q^2-s\equiv -(Q+s+1)\pmod\theta$ and $(F^*)^{Q-1}=\ker\Nm$, we have
$(F^*)^{D_0}=G_0$, so $u$ runs through the coset $cG_0$.

If $c\in G_0$, choose $a$ with $u=1$; then $\Delta_1(1)=0$, and $f_c$ is
not planar. Let $c\notin G_0$ and $u\in cG_0$, so that $u\notin G_0$ and
in particular $u\ne 1$, and suppose that $\Delta_u(x)=0$. Write
$u=w^{Q-1}$ with $w\in F^*$; then $w\notin K$, so
\[
z=w-w^{Q^2}\qquad\text{and}\qquad \zeta=w^{-Q}-w^{-Q^2}
\]
are non-zero, and $\T(z)=\T(\zeta)=0$. We have $wu=w^Q$ and
$w^{-Q}u=w^{-1}$, and, as $\T(y^Q)=\T(y)$,
\[
\T(w^Qx^{sQ})=\T(wx^s),\quad \T(w^Qx^{Q^2})=\T(w^{Q^2}x),\quad
\T(w^{-1}x^{Q^2})=\T(w^{-Q}x),\quad \T(w^{-1}x^{sQ})=\T(w^{-Q^2}x^s).
\]
Hence
\[
\T\bigl(w\,\Delta_u(x)\bigr)=\T(wx)-\T(w^{Q^2}x)=\T(zx),\qquad
\T\bigl(w^{-Q}\Delta_u(x)\bigr)=\T(w^{-Q}x^s)-\T(w^{-Q^2}x^s)=\T(\zeta x^s),
\]
so $\T(zx)=\T(\zeta x^s)=0$, and hence $\T(z^sx^s)=\T(zx)^s=0$. Now
$\zeta=w\,z^{Q^2}/\Nm(w)$, so the element
\[
R_0=\frac{\zeta}{z^s}=\frac{w\,z^{Q^2-s}}{\Nm(w)}\qquad\text{satisfies}\qquad
R_0^{\,Q-1}=u\,\bigl(z^{Q-1}\bigr)^{Q^2-s}\in uG_0 .
\]
As $1\notin uG_0$, we have
$R_0\notin K$, so $z^s$ and $\zeta$ are linearly independent over $K$. The
two $K$-linear forms $y\mapsto\T(z^sy)$ and $y\mapsto\T(\zeta y)$ on $F$
therefore have a common kernel of dimension $1$, and this kernel is $K$,
since $\T(z^s)=\T(\zeta)=0$. Hence $x^s\in K$, so $x\in K$, and
$\Delta_u(x)=(1-u)(x+x^s)=0$ gives $\sigma(x)=-x$. As $\sigma|_K$ has odd
order $r$, $x=\sigma^r(x)=-x$, so $x=0$. Thus $f_c$ is planar.
\end{proof}

For a generator $c$ of $\ker\Nm$, we have $c\notin G_0$ exactly
when $g_0>1$. By Lemma~\ref{lem:g0}, this occurs if and only if
$(i,j)$ is exceptional or $q\equiv1\pmod 3$.
For generator coefficients, the sufficiency in
Proposition~\ref{prop:planar} follows from \cite[Theorem~4]{Bie}. If $g_0=1$, then $G_0=\ker\Nm$, so we can choose $u=1$
in the preceding proof for every $c\in\ker\Nm$. Thus none of these
binomials is planar. For
$j=2$ and $D_0$ as in the proof we have $f_c(ax)=a^{q^i+1}f_{ca^{D_0}}(x)$, so
planarity of $f_c$ depends only on the coset $cG_0$. As $\xi^{Q-1}$
generates $\ker\Nm$, the cosets of $G_0$ are the sets $\xi^{(Q-1)h}G_0$,
$0\le h<g_0$, and $\xi^{(Q-1)h}G_0$ contains a generator of $\ker\Nm$ if and
only if $\gcd(h,g_0)=1$.
For these cosets the `if' part of Proposition~\ref{prop:planar} also
follows from \cite[Theorem~4]{Bie}; if $g_0$ is prime, for instance if
$(i,j)$ is exceptional and $q\in\{3,5\}$, or if $(i,j)$ is not exceptional
and $q\equiv 1\pmod 3$, these are all cosets other than $G_0$. If $g_0$ is
composite, exactly $g_0-1-\varphi(g_0)$ cosets other than $G_0$ contain no
generator; for the exceptional pair $(q,r,i,j)=(7,5,1,2)$ we have
$g_0=57$ and $20$ such cosets. By Remark~\ref{rem:GK} below, the commutative
semifields associated with $f_c$ for $c$ in these cosets belong to the
family of G\"olo\u{g}lu and K\"olsch \cite{GK}; we do not know whether they
are isotopic to those obtained from generator coefficients
(Section~\ref{sec:concl}).

\begin{remark}\label{rem:GK}
For $j=2$, G\"olo\u{g}lu and K\"olsch \cite[Theorem~4.3]{GK} show that for
generator coefficients $c$, in the cases of \cite{ZKW,Bie}, the map $f_c$ is
$\mathrm{GL}(3,Q)$-equivalent to a map of the family of
\cite[Theorem~1.9]{GK}. For $p$ odd and $j=2$ this holds for every
$c\in\ker\Nm\setminus G_0$. For $j=1$ it holds for the binomial obtained by
the substitution $x\mapsto x^{q^{-i}}$ of the proof of
Proposition~\ref{prop:planar}, which replaces $(i,1)$ by $(3r-i,2)$; this
substitution is an $\F_p$-linear bijection, so it does not change the
strong isotopy class of the associated presemifield. Let
$j=2$ and $s=q^i$ as in that proof, write $c=w^{Q-1}$ with $w\in F^*$, and
put $\mathcal S(v)=w^Qv^{Qs}$,
an $s$-semilinear bijection of the $K$-space $F$, and
$J(u\wedge v)=uv^{Q^2}-u^{Q^2}v$ on $\Lambda^2_KF$. Then
$J(v\wedge \mathcal S(v))=w\,f_c(v)$, and $J$ is a $K$-linear isomorphism onto $F$,
because every element of $\Lambda^2_KF$ is decomposable and
$J(u\wedge v)=0$ only if $u$ and $v$ are linearly dependent over $K$. As
$f_c$ is planar (Proposition~\ref{prop:planar}), the additive map
$v\mapsto f_c(v+h)-f_c(v)-f_c(h)=w^{-1}J(v\wedge \mathcal S(h)+h\wedge \mathcal S(v))$ is
injective for $h\ne 0$. If $U$ were an $\mathcal S$-invariant $K$-subspace of
dimension $1$ or $2$ and $0\ne h\in U$, this map would send $U$ into
$w^{-1}J(\Lambda^2_KU)$, which has fewer elements than $U$.

Define $\widehat{\mathcal S}$ on the dual space by
\[
\widehat{\mathcal S}(\ell)(v)=\ell(\mathcal S^{-1}(v))^s.
\]
Choose a non-zero $K$-linear form $x$ on $F$ and set
$z=\widehat{\mathcal S}(x)$ and $y=\widehat{\mathcal S}^{\,2}(x)$.
Then $x,z,y$ form a basis of the dual space. Otherwise $x$ would
lie in a $\widehat{\mathcal S}$-invariant subspace $W$ of dimension
$1$ or $2$. Since $\widehat{\mathcal S}(W)=W$, the common kernel
of the forms in $W$ would be a non-zero proper $\mathcal S$-invariant
subspace of $F$, a contradiction.

In the coordinates $(x,y,z)$ we get $\mathcal S(v)=(-Cx^s-Ay^s-Bz^s,\,z^s,\,x^s)$ for some
$A,B,C\in K$, with $A\ne 0$ as $\mathcal S$ is bijective, and the cross product
$v\times \mathcal S(v)$ equals $(-F_3,\,-F_1-BF_3,\,F_2)$ with
\begin{gather*}
F_1=x^{s+1}+Ay^sz+Bx^sy+Cx^sz,\qquad F_2=Ay^{s+1}+z^sx+Bz^sy+Cx^sy,\\
F_3=z^{s+1}-x^sy,
\end{gather*}
which are the polynomials of \cite[Theorem~1.9]{GK} for the automorphism
$x\mapsto x^s$ and the parameters $A,B,C$. So $f_c=L_1\circ(F_1,F_2,F_3)\circ
L_2$ with $K$-linear bijections $L_1$, $L_2$, and the condition of
\cite[Theorem~1.9]{GK} holds: the equation
$t^{s^2+s+1}+Ct^{s^2+s}+Bt^{s^2}+A=0$ has no solution $t\in K$, since a
solution would be non-zero, as $A\ne 0$, and
$\mathcal S(t,t^{-s},1)=t^s\,(t,t^{-s},1)$ would give an
$\mathcal S$-invariant subspace of dimension $1$.
\end{remark}

By Propositions~\ref{prop:zkw} and~\ref{prop:planar}, $k(a)=0$ for all
$a\in\ker\Nm\setminus G_0$ if $p$ is odd. This agrees with
Corollary~\ref{cor:deg} and Proposition~\ref{prop:raddeg}: such $a$ are
different from $1$ and have $W_d(a)=0$, hence $k(a)=0$. As for
\cite{BCL}, for $b\ne 0$ the quadratic forms $\Tr(bf_c(x))$ of
\cite{ZKW,Bie}, which are non-degenerate over $\F_p$ when $f_c$ is planar,
correspond to degenerate
sesquilinear forms $H_a$ over $K$,
while Theorem~\ref{thm:main} concerns all $a\in F$.

\subsection{Cyclic codes and finite geometry}

For $p=2$, the words
\[
c_{\beta,\gamma}=
\bigl(\Tr(\beta x^{\kappa_2}+\gamma x^{\kappa_1})\bigr)_{x\in F^*},
\qquad \beta,\gamma\in F,
\]
form a binary cyclic code of length $N$. Since both exponents are
coprime to $N$, each word with $\beta\ne0$ has weight
$(Q^3-W_d(a))/2$ for some $a\in F$, with each $a$ occurring $N$ times.
If $\beta=0\ne\gamma$, the weight is $Q^3/2$.
We have $W_d(0)=0$ since $x\mapsto x^d$ permutes $F$.
For $a\ne0$, Theorem~\ref{thm:main} gives $|W_d(a)|\le qQ^2<Q^3$.
Thus only $(\beta,\gamma)=(0,0)$ gives the zero word, so the
code has dimension $2n$. Theorem~\ref{thm:main} also gives its
weight distribution.

The quadratic-form method of Section~\ref{sec:nondeg} has been used
to determine weight distributions for many pairs of Gold-type
exponents \cite{LY16,Luo,LF08,LLX,LTW10,ZHJYC}.
To our knowledge, the cases treated there do not include the pairs
$(i,i+rj)$ over $\F_{q^{3r}}$ for $r\ge5$.

In geometric terms, for $\Nm(a)=1$ the set of absolute points is one of the
sets of \cite[Proposition~13]{DD}: for $a=1$ a cone with vertex $[1]$ over
$\nu$ points of a line (for $\nu=0$ the point $[1]$ alone), and for $a\ne 1$
a set with $Q+1$ or $2Q+1$ points
(Proposition~\ref{prop:Mg}). The geometric classification does not give the
frequencies; these come from Lemma~\ref{lem:nv},
Proposition~\ref{prop:param} and the power moments.

\section{Numerical verification}\label{sec:numerics}

We computed all spectra using exact integer arithmetic, independently
of the predicted distributions. For $p=2$, we used the
Walsh--Hadamard transform. For odd $p$, an integer Fourier transform
on $(F,+)$ gave the counts
\[
A_u(a)=\#\{x\in F:\Tr(x^d-ax)=u\},\qquad u\in\F_p,
\]
simultaneously for all $a\in F$. We verified that
$A_1(a)=\cdots=A_{p-1}(a)$ and hence obtained
$W_d(a)=A_0(a)-A_1(a)$.

\emph{Exact spectra.} The six pairs $(q,r)$ in Table~\ref{tab:spectra}
give $88$ admissible tuples $(q,r,i,j)$. We used every $i$ with
$1\le i<3r$ and $\gcd(i,3r)=1$, and both $j=1$ and $j=2$. For each tuple we computed
$W_d(a)$ for every $a\in F^*$, for a total of $77\,681\,416$
evaluations with multiplicity. There are $87$ distinct pairs $(F,d)$
because $d_{4,1}=d_{7,2}=218$ for $(q,r)=(2,3)$.
In each case the multiset of values, $W_d(1)$ and the norm conditions agreed
with Theorem~\ref{thm:main}. The class counts agreed with
Theorem~\ref{thm:classes}.
For $(q,r)=(3,5)$, outside Table~\ref{tab:spectra}, we also checked
the two exponents $3^5+2$ and $3^{10}+2$ of (Z)
over $\F_{3^{15}}$. Both gave the four-valued spectrum of
Corollary~\ref{cor:four}.

\begin{table}[ht]
\centering\small
\caption{The values $W_d(a)$, $a\ne 0$, for $d=d_{i,j}$, written as
value$\,:\,$multiplicity. For fixed $(q,r)$ the spectrum depends only on
$\nu$; the fourth column is the number of equivalence classes.}
\label{tab:spectra}
\begin{tabular}{llll>{\raggedright\arraybackslash}p{8.4cm}}
\toprule
$(q,r)$ & $n$ & $\nu$ & cl. & spectrum\\
\midrule
$(2,3)$ & $9$ & $0$ & $3$ &
$-64{:}1$, $-32{:}108$, $0{:}285$, $32{:}108$, $64{:}9$\\
$(3,3)$ & $9$ & $1$ & $3$ &
$-243{:}3159$, $0{:}13337$, $243{:}3159$, $729{:}27$\\
$(4,3)$ & $18$ & $2$ & $3$ &
$-1024{:}32256$, $0{:}197567$, $1024{:}32256$, $4096{:}64$\\
$(5,3)$ & $9$ & $0$ & $3$ &
$-15625{:}1$, $-3125{:}193725$, $0{:}1565547$, $3125{:}193725$,
$15625{:}126$\\
$(2,5)$ & $15$ & $0$ & $4$ &
$-1024{:}1$, $-256{:}7920$, $0{:}16893$, $256{:}7920$, $1024{:}33$\\
$(2,5)$ & $15$ & $3$ & $2$ &
$-256{:}7920$, $0{:}16896$, $256{:}7920$, $1024{:}30$, $2048{:}1$\\
$(2,7)$ & $21$ & $0$ & $6$ &
$-16384{:}1$, $-2048{:}520128$, $0{:}1056765$, $2048{:}520128$,
$16384{:}129$\\
$(2,7)$ & $21$ & $3$ & $3$ &
$-2048{:}520128$, $0{:}1056768$, $2048{:}520128$, $16384{:}126$,
$32768{:}1$\\
\bottomrule
\end{tabular}
\end{table}

\emph{Intermediate results.} On the fields in Table~\ref{tab:spectra}
we tested both values of $j$ and all admissible $i$, with two
restrictions. We used $i\in\{1,2\}$ for $(q,r)=(4,3)$ and $i=1$
for $(q,r)\in\{(5,3),(2,7)\}$.
We checked Proposition~\ref{prop:niho} and Lemma~\ref{lem:degeneracy}.
We computed $k(a)$ for all $a\in F^*$ to test
Lemmas~\ref{lem:rad} and~\ref{lem:descent} and
Proposition~\ref{prop:nondeg}. For $\Nm(a)\ne1$ we found
$k(a)\in\{1,3\}$ for $p=2$ and $k(a)\in\{0,1,2\}$ for odd $p$.
We also computed $M_g$ for every $[g]$ and checked
Proposition~\ref{prop:Mg}, Lemma~\ref{lem:nv} and the value of $n_s$
in Proposition~\ref{prop:param}.

\noindent\begin{minipage}{\linewidth}
\emph{Norm-one elements.} In a separate test, we made $431\,900$
comparisons, counted with multiplicity over the following $26$ tuples.
\begin{center}
\begin{tabular}{llr}
\toprule
$(q,r)$ & $(i,j)$ & Tuples\\
\midrule
$(2,3)$ & all admissible pairs & $12$\\
$(4,3)$ & $(1,1),(2,1)$ & $2$\\
$(3,3),(5,3),(7,3),(2,5),(3,5),(2,7)$ & $(1,1),(1,2)$ & $12$\\
\bottomrule
\end{tabular}
\end{center}
\end{minipage}\par\medskip
For each tuple, let $U=\ker\Nm\setminus\{1\}$ and take $h$ as in
Corollary~\ref{cor:deg}. We verified that
\[
\{a\in U:W_d(a)=Q^2\}
=\{a\in U:k(a)=r\}
=\{v^h:v\in\cV(F,\tau)\}\setminus\{1\}.
\]
In each case this set had $Q+1-\nu$ elements and was contained
in $G_0$. The remaining values of $k(a)$ on $\ker\Nm$, including
$k(1)$, agreed with Proposition~\ref{prop:raddeg}.

\emph{Larger fields.} For $(q,r)=(3,7)$, $i\in\{1,2\}$, and
$(q,r)=(5,5)$, $i=1$, and both $j$, we realised $F$ as a cubic extension
of $K$ and enumerated the $\theta$ points of $\PF$. Computing $u^d$ for
each point, we counted the points $[u]$ with $\T(u^d-u)=0$; their number
$M'(1)$ is $1+Q\nu$, so the first step of the proof of
Proposition~\ref{prop:niho} gives $W_d(1)=1-\theta+Q\,M'(1)=Q^2(\nu-1)$.
Independently of $d$, the number $M(1)$ of absolute points of $H_1$ is
also $1+Q\nu$, and $n_v=\nu$ and $n_s=Q+1-\nu$. For instance $M(1)=8749$ and
$2188$ for $(q,r,i)=(3,7,1)$, $j=1,2$, and $M(1)=1$ and $18751$ for
$(5,5,1)$, $j=1,2$.

\emph{Arithmetic and equivalence.} Lemma~\ref{lem:arith} was checked for
all $p\le 13$, $e\le 4$, $r\le 15$ and all $(i,j)$. For $p\le 7$ and the
same $e$, $r$ we compared the orbits $\{p^sd,\,p^sd^{-1}\}$ of all
$d_{i,j}$ and confirmed Theorem~\ref{thm:classes}. In the same way we
confirmed Proposition~\ref{prop:ineq} for $p\le 13$, $e\le 6$, $r\le 15$
with $n\le 330$, Proposition~\ref{prop:r3} for $p\le 7$, $e\le 3$, and
Proposition~\ref{prop:kasami} for all $19$ pairs $(q,r)$ with $p=2$,
$r\ge 5$ and $n\le 75$. Proposition~\ref{prop:bcl} was checked for
$(q,r)=(2,5)$ and $(2,7)$. The searches in Section~\ref{sec:known} covered all $506$ classes
over $\F_{3^9}$ and all $3892$ classes over $\F_{2^{18}}$.
Over $\F_{3^{45}}$ we verified that the $19$ classes from our
construction and the two classes of (Z) are pairwise distinct.
Over $\F_{3^9}$ we also verified the class assignments in
Section~\ref{sec:known} for the exponents listed in \cite{SM23}.
The arithmetic assertions of Section~\ref{sec:concl} on even $r$ were checked for all
prime powers $q\le 27$, all even $r\le 20$ and all $(i,j)$, and those on
other degrees for all prime powers $q\le 11$, $r\in\{3,5,7,9\}$,
$4\le m\le 9$ and all admissible $(i,j)$.

\emph{Planar binomials.} For Section~\ref{sec:zkw}, we computed $k(a)$ for every $a\in\ker\Nm$
for the eight exceptional pairs at $(q,r)=(3,5)$ and all twelve
pairs at $(7,3)$. For each $(i,j)$, the number of elements with $k(a)\ne0$ was
$241$ for $(q,r)=(3,5)$ and $343$ for $(q,r)=(7,3)$.
All these elements belonged to $G_0$.

For random $b$, we compared the radical dimension of $\Tr(bf_c(x))$
over $\F_p$ with $e\,k(a)$, taking $a$ from Proposition~\ref{prop:zkw}.
We tested generators $c$ of $\ker\Nm$ for
$(q,r)\in\{(3,5),(7,3),(5,5),(9,5),(7,5)\}$.
For $(3,5),(5,5)$ and $(7,3)$ we also tested $c\in G_0$ and
observed degenerate forms.

When $g_0>1$ and $c$ was a generator, all tested forms were non-degenerate.
For $(q,r,i,j)=(3,3,1,1)$ and $(5,3,1,1)$, both with $g_0=1$,
we found degenerate forms for a generator $c$.
In a separate test with a generator $c$, we sampled $3000$ random values
of $b$ for each of two tuples. We found $13$ degenerate forms
for $(3,5,1,1)$ ($g_0=1$) and none for $(3,5,1,2)$ ($g_0=13$).

For $(q,r,i,j)=(7,5,1,2)$,
where $g_0=57$, we determined
the rank over $\F_7$ of the map $\Delta_u$ of the proof of
Proposition~\ref{prop:planar} for all $\theta=282\,492\,057$ elements
$u\in\ker\Nm$; as $\Delta_{u^p}(x^p)=\Delta_u(x)^p$, it suffices to take
one $u$ in each orbit of $u\mapsto u^p$. Exactly $16\,801$ of these maps
are singular, all with $u\in G_0$: the kernel has dimension $7$ for $u=1$
and dimension $5$ for the other $16\,800$. These numbers agree with the
number $1+(Q+1-\nu)=Q+2-\nu=16\,801$ of elements $a\in\ker\Nm$ with
$k(a)\ne 0$ and with the values $k(1)=r+2=7$ and $k(a)=r=5$ of
Proposition~\ref{prop:raddeg}. All $\Delta_u$ with $u$ in one
of the $36$ cosets of $G_0$ that contain a generator, or in one of the
$20$ other cosets, are non-singular.

\section{Concluding remarks}\label{sec:concl}

Our cubic analogue of Niho's reduction gives
$W_d(a)=Q(M(a)-Q-1)$, where $M(a)$ counts the absolute points
of $H_a$. We count these points separately for degenerate and non-degenerate
forms and recover the remaining frequencies from the first two
power moments. The following questions remain open.

\begin{enumerate}[label=\textup{(\arabic*)}]
\item \emph{Even $r$.} Our proof uses that $r$ is odd at several points,
for instance in Lemma~\ref{lem:arith}, in \eqref{eq:fixsigma2}, in
Lemmas~\ref{lem:WS}(c) and~\ref{lem:descent}(c) and in
Proposition~\ref{prop:raddeg}. Let $r$
be even, $\gcd(i,3r)=1$ and $j\in\{1,2\}$. Then $i$ is odd,
$\gcd(q^i+1,N)=q+1$ divides $q^iQ^j+1$, and \eqref{eq:defd} has exactly
$q+1$ solutions modulo $N$. Writing $d=1+(Q-1)y$, the congruence \eqref{eq:defd} becomes
\[
(q^i+1)\,y\equiv q^i\,\frac{Q^j-1}{Q-1}\pmod\theta ,
\]
and $\gcd(q^i+1,\theta)=\gcd(q+1,3)$. If $q\equiv 2\pmod 3$, the
right-hand side is $\equiv -j\not\equiv 0\pmod 3$, so no solution
satisfies $d\equiv 1\pmod{Q-1}$; otherwise exactly one solution does. For
$q\not\equiv 2\pmod 3$ this solution is coprime to $N$ if and only if
$3\nmid i+rj$. Indeed, $\gcd(q^iQ^j+1,N)=q^{\gcd(i+rj,3)}+1$, so a
solution coprime to $N$ forces $3\nmid i+rj$; conversely, if
$3\nmid i+rj$, every prime divisor of $\gcd(d,N)$ divides
$\gcd(q^iQ^j+1,N)=q+1$, hence $Q-1$, which is impossible as
$d\equiv 1\pmod{Q-1}$. For $q\not\equiv2\pmod 3$ and $3\nmid i+rj$,
Proposition~\ref{prop:niho} applies to this $d$.
Determine the distribution of $W_d(a)$ as $a$ ranges over $F^*$.
\item \emph{Other degrees.} Let $r$ be odd, replace $F/K$ by an extension
of degree $m\ge 4$ and $\tau$ by $x\mapsto x^{Q^j}$, $1\le j<m$, and let
$\gcd(i,mr)=\gcd(j,m)=1$. If $m$ is even, the analogue of \eqref{eq:defd}
has no solution: $i$ and $j$ are odd, $q+1$ divides $q^i+1$ and $Q^m-1$,
and $q^iQ^j+1=q^{i+rj}+1\equiv 2\pmod{q+1}$. If $m$ is odd, the arguments
of Lemma~\ref{lem:arith} and Proposition~\ref{prop:niho} give a
normalised solution $d\equiv 1\pmod{Q-1}$, coprime to $Q^m-1$, with
$W_d(a)=Q\bigl(M(a)-(Q^{m-1}-1)/(Q-1)\bigr)$, where $M(a)$ is the number of
absolute points of a sesquilinear form on $\F_Q^m$. For $m=5$ the sets of
absolute points of degenerate correlations of $\mathrm{PG}(4,Q)$ other than
degenerate polarities have been determined by Durante and Grimaldi
\cite{DG22}. For odd $m\ge5$, determine the distribution of $W_d(a)$ as $a$
ranges over $F^*$.
\item \emph{The other solution.} For $q\equiv 1\pmod 4$ the solution
$d+N/2$ of \eqref{eq:defd} is also coprime to $N$
(Lemma~\ref{lem:arith}(d)). Determine its spectrum. By
Remark~\ref{rem:norm} its Weil sums are integers if and only if $e$ is
even, and for $e$ odd it is at least five-valued.
\item \emph{The case $q\equiv 2\pmod 3$.} Here $p\equiv 2\pmod 3$, $e$ and
$n=3re$ are odd, and all $d_{i,j}$ are five-valued. Find four-valued
decimations over $\F_{q^{3r}}$ for such $q$, or show that there are none.
\item \emph{Planar binomials.} For $p$ odd and composite $g_0$,
Proposition~\ref{prop:planar} gives planar binomials $f_c$ with $c$ in
cosets of $G_0$ that contain no generator of $\ker\Nm$, for instance in
$20$ cosets for $(q,r,i,j)=(7,5,1,2)$. By Remark~\ref{rem:GK} the
associated commutative semifields belong to the family of
\cite[Theorem~1.9]{GK}. Which of them are isotopic to those obtained from
generator coefficients?
\end{enumerate}

\par\medskip
\noindent\textbf{Declaration of generative AI use:}
The author used Claude (Anthropic) to assist in reviewing
the numerical verification code.
\par

\end{document}